%% file: icst2027-tablao.tex
\PassOptionsToPackage{kerning}{microtype}
\documentclass[10pt,conference,letterpaper]{IEEEtran}

\usepackage{cite}
\usepackage{inconsolata}
\usepackage{amsmath,amssymb,amsfonts}
\usepackage{amsthm}
\theoremstyle{definition}
\newtheorem{definition}{Definition}
\usepackage{algorithm}
\usepackage{algorithmic}
\usepackage{graphicx}
\usepackage{textcomp}
\usepackage[table]{xcolor}
\usepackage[T1]{fontenc}
\usepackage[utf8]{inputenc}
\usepackage[main=american]{babel}
\usepackage{xspace}
\usepackage[group-minimum-digits=4,round-mode=none]{siunitx}
\usepackage[]{subcaption}
\usepackage{colortbl}
\usepackage{adjustbox}
\usepackage{multirow}
\usepackage{csquotes}
\usepackage{microtype}
\usepackage{tikz}
\usetikzlibrary{arrows.meta, positioning, shapes.multipart, shapes.geometric, calc,
  backgrounds, fit, patterns, decorations.pathreplacing}
\usepackage{listings}
\usepackage{booktabs}
\usepackage{tabularx}
\usepackage{pgfplots}
\pgfplotsset{compat=1.18}
\usepgfplotslibrary{groupplots}
\usepackage{tcolorbox}

\usepackage[textsize=tiny]{todonotes}
\usepackage{marginnote}

\usepackage[inline]{enumitem}
\newlist{rqlist}{enumerate}{1}
\setlist[rqlist,1]{label=\textbf{RQ\arabic*:}, ref=\arabic*, nosep, left=0pt}

\newcommand{\toolname}[1]{\textup{\textsc{#1}}\xspace}
\newcommand{\tablao}{\toolname{Tablao}}
\newcommand{\fandango}{\toolname{Fandango}}
\newcommand{\peach}{\toolname{Peach}}
\newcommand{\isla}{\toolname{ISLa}}
\newcommand{\sbpt}{language-based partition testing\xspace}
\newcommand{\Sbpt}{Language-based partition testing\xspace}

\newcommand{\noturns}{\toolname{TablaoNoTurns}}
\newcommand{\nopart}{\toolname{TablaoNoPart}}

\newcommand{\Ahat}{\ensuremath{\hat{A}_{12}}\xspace}

\definecolor{accent}{RGB}{166,220,234}
\colorlet{tableheader}{accent!25}
\definecolor{grammarnonterm}{RGB}{30,110,140}
\definecolor{grammarlogic}{RGB}{110,120,130}
\definecolor{grammarterm}{RGB}{75,75,75}
\definecolor{classfill}{RGB}{113,194,107}
\definecolor{classdark}{RGB}{46,125,50}
\definecolor{tablaocolor}{RGB}{28,132,180}
\definecolor{basecolor}{RGB}{238,123,69}
\newcommand{\gnt}[1]{\textcolor{grammarnonterm}{\texttt{#1}}}

\newcommand{\highlight}[1]{%
  \begin{tcolorbox}[leftrule=1mm,rightrule=1mm,toprule=0mm,bottomrule=0mm,%
    left=4pt,right=4pt,top=3pt,bottom=3pt,colback=accent!25,colframe=accent,boxsep=0pt]%
  \emph{#1}%
  \end{tcolorbox}%
}

\usepackage{pbalance}

\usepackage[draft]{hyperref}

\mathchardef\UrlBreakPenalty=10000
\mathchardef\UrlBigBreakPenalty=10000
\DeclareUrlCommand\doisuffix{\mathchardef\UrlBreakPenalty=100 \urlstyle{same}}
\def\splitdoi 10.#1\relax{10.\doisuffix{#1}}
\newcommand{\doi}[1]{\splitdoi#1\relax}
\usepackage[capitalise]{cleveref}
\crefname{rqlisti}{RQ}{RQs}
\Crefname{rqlisti}{RQ}{RQs}
\crefformat{rqlisti}{RQ#2#1#3}
\crefname{definition}{Definition}{Definitions}
\crefname{algorithm}{Algorithm}{Algorithms}

\input{generated/numbers}
\input{generated/peach-branches}
\newcommand{\bestbaselinebranches}[1]{\fpeval{max(\tn{rq4/coverage/branches@k/fandango/#1/other_median},\tn{rq2/peach/free/branches@k/#1/median})}}
\newcommand{\branchratio}[1]{\fpeval{\tn{rq4/coverage/branches@k/fandango/#1/tablao_median}/\bestbaselinebranches{#1}}}
\newcommand{\maxbranchgainpct}{\fpeval{round(100*(max(
  \branchratio{png_large},\branchratio{bmp_large},\branchratio{tga_large},\branchratio{wave_large},
  \branchratio{tar_large},\branchratio{cbor_large},\branchratio{json_large},\branchratio{xml_large})-1),0)}\%}
\newcommand{\meanbranchgainpct}{\fpeval{round(100*((
  \branchratio{png_large}+\branchratio{bmp_large}+\branchratio{tga_large}+\branchratio{wave_large}+
  \branchratio{tar_large}+\branchratio{cbor_large}+\branchratio{json_large}+\branchratio{xml_large})/8-1),1)}\%}
\makeatletter
\def\tn@psmall{\ensuremath{{<}0.001}}
\newcommand{\pv}[1]{$p$\,\expandafter\ifx\csname tn@#1\endcsname\tn@psmall\else$=$\,\fi\tn{#1}}
\makeatother

\begin{document}
% arXiv version only: delete this notice for the camera-ready.
\AddToHookNext{shipout/foreground}{\put(\dimexpr(\paperwidth-\textwidth)/2\relax,-40pt){\parbox[b]{\textwidth}{\centering\fontsize{6.5}{7.5}\selectfont
Accepted at the IEEE International Conference on Software Testing, Verification and Validation (ICST) 2027.
\copyright{} 2027 IEEE. Personal use of this material is permitted. Permission from IEEE must be obtained for all other uses, in any current or future media, including reprinting/republishing this material for advertising or promotional purposes, creating new collective works, for resale or redistribution to servers or lists, or reuse of any copyrighted component of this work in other works.}}}

\title{Language-Based Partition Testing}

\author{%
\IEEEauthorblockN{José Antonio Zamudio Amaya\IEEEauthorrefmark{1}, Lukas Krodinger\IEEEauthorrefmark{2}, Gordon Fraser\IEEEauthorrefmark{2} and Andreas Zeller\IEEEauthorrefmark{1}}
\IEEEauthorblockA{\IEEEauthorrefmark{1}CISPA Helmholtz Center for Information Security, Saarbrücken, Germany, \{jose.zamudio, andreas.zeller\}@cispa.de}
\IEEEauthorblockA{\IEEEauthorrefmark{2}University of Passau, Passau, Germany, \{lukas.krodinger, gordon.fraser\}@uni-passau.de}}

\maketitle

\begin{abstract}
\input{sections/abstract}
\end{abstract}


\input{sections/introduction}
\input{sections/background}
\input{sections/approach}
\input{sections/evaluation}
\input{sections/results}

\input{sections/summary}
\input{sections/threats}
\input{sections/limitations}
\input{sections/related}
\input{sections/conclusion}

\section*{Data Availability}
\input{sections/availability}

\section*{Use of Generative AI}
\input{sections/acknowledgments}

\section*{Acknowledgments}
\input{sections/funding}

\clearpage
\bibliographystyle{IEEEtran}
\bibliography{bibliography}

\end{document}

%% file: generated/numbers.tex
\providecommand{\tn}[1]{\ifcsname tn@#1\endcsname\csname tn@#1\endcsname\else\textbf{??\detokenize{#1}}\fi}
\expandafter\def\csname tn@rq1/invariance/ari/count\endcsname{32}
\expandafter\def\csname tn@rq1/invariance/ari/min\endcsname{0.61}
\expandafter\def\csname tn@rq1/invariance/identical\endcsname{15}
\expandafter\def\csname tn@rq1/setup/inference_median/median\endcsname{4.43}
\expandafter\def\csname tn@rq2/bmp_large/tablao-nopartition/valid_600\endcsname{0}
\expandafter\def\csname tn@rq2/bmp_large/tablao-noturns/valid_600\endcsname{605}
\expandafter\def\csname tn@rq2/peach/free/branches@k/bmp_large/median\endcsname{157}
\expandafter\def\csname tn@rq2/peach/free/branches@k/cbor_large/median\endcsname{34}
\expandafter\def\csname tn@rq2/peach/free/branches@k/json_large/median\endcsname{66}
\expandafter\def\csname tn@rq2/peach/free/branches@k/png_large/median\endcsname{345}
\expandafter\def\csname tn@rq2/peach/free/branches@k/tar_large/median\endcsname{382}
\expandafter\def\csname tn@rq2/peach/free/branches@k/tga_large/median\endcsname{120}
\expandafter\def\csname tn@rq2/peach/free/branches@k/wave_large/median\endcsname{222}
\expandafter\def\csname tn@rq2/peach/free/branches@k/xml_large/median\endcsname{702.5}
\expandafter\def\csname tn@rq2/peach/free/classes@k/bmp_large/median\endcsname{6}
\expandafter\def\csname tn@rq2/peach/free/classes@k/cbor_large/median\endcsname{3}
\expandafter\def\csname tn@rq2/peach/free/classes@k/json_large/median\endcsname{1}
\expandafter\def\csname tn@rq2/peach/free/classes@k/png_large/median\endcsname{7}
\expandafter\def\csname tn@rq2/peach/free/classes@k/tar_large/median\endcsname{3}
\expandafter\def\csname tn@rq2/peach/free/classes@k/tga_large/median\endcsname{5}
\expandafter\def\csname tn@rq2/peach/free/classes@k/wave_large/median\endcsname{3}
\expandafter\def\csname tn@rq2/peach/free/classes@k/xml_large/median\endcsname{2}
\expandafter\def\csname tn@rq2/peach/free/code/peach/recovered_missing_pct\endcsname{97.2}
\expandafter\def\csname tn@rq2/peach/free/code/peach/recovered_seen_pct\endcsname{15.6}
\expandafter\def\csname tn@rq2/peach/free/top_share_pct/median\endcsname{87.7}
\expandafter\def\csname tn@rq2/png_large/tablao-nopartition/valid_600\endcsname{12}
\expandafter\def\csname tn@rq2/png_large/tablao-noturns/valid_600\endcsname{1496}
\expandafter\def\csname tn@rq2/tar_large/fandango/missed_600\endcsname{12}
\expandafter\def\csname tn@rq2/tar_large/fandango/valid_600\endcsname{5086}
\expandafter\def\csname tn@rq2/tga_large/tablao-nopartition/valid_600\endcsname{520}
\expandafter\def\csname tn@rq2/wave_large/fandango/valid_600\endcsname{1831}
\expandafter\def\csname tn@rq3/ablation/tablao-budget16/wins\endcsname{7}
\expandafter\def\csname tn@rq3/ablation/tablao-budget64/wins\endcsname{4}
\expandafter\def\csname tn@rq3/classes@T/fandango/share_pct\endcsname{31.3}
\expandafter\def\csname tn@rq3/classes@T/tablao-nopartition/share_pct\endcsname{42.9}
\expandafter\def\csname tn@rq3/classes@T/tablao-noturns/share_pct\endcsname{83.4}
\expandafter\def\csname tn@rq3/classes@T/tablao/share_pct\endcsname{89.0}
\expandafter\def\csname tn@rq3/classes@k/bmp_large/fandango\endcsname{0}
\expandafter\def\csname tn@rq3/classes@k/bmp_large/tablao\endcsname{46}
\expandafter\def\csname tn@rq3/classes@k/bmp_large/tablao-nopartition\endcsname{0}
\expandafter\def\csname tn@rq3/classes@k/bmp_large/tablao-noturns\endcsname{40}
\expandafter\def\csname tn@rq3/classes@k/cbor_large/fandango\endcsname{15}
\expandafter\def\csname tn@rq3/classes@k/cbor_large/tablao\endcsname{20}
\expandafter\def\csname tn@rq3/classes@k/cbor_large/tablao-nopartition\endcsname{19}
\expandafter\def\csname tn@rq3/classes@k/cbor_large/tablao-noturns\endcsname{13}
\expandafter\def\csname tn@rq3/classes@k/fandango/share_pct\endcsname{16.5}
\expandafter\def\csname tn@rq3/classes@k/json_large/fandango\endcsname{15}
\expandafter\def\csname tn@rq3/classes@k/json_large/tablao\endcsname{19}
\expandafter\def\csname tn@rq3/classes@k/json_large/tablao-nopartition\endcsname{17}
\expandafter\def\csname tn@rq3/classes@k/json_large/tablao-noturns\endcsname{14}
\expandafter\def\csname tn@rq3/classes@k/png_large/fandango\endcsname{0}
\expandafter\def\csname tn@rq3/classes@k/png_large/tablao\endcsname{30}
\expandafter\def\csname tn@rq3/classes@k/png_large/tablao-nopartition\endcsname{3}
\expandafter\def\csname tn@rq3/classes@k/png_large/tablao-noturns\endcsname{19.5}
\expandafter\def\csname tn@rq3/classes@k/tablao-nopartition/share_pct\endcsname{28.3}
\expandafter\def\csname tn@rq3/classes@k/tablao-noturns/share_pct\endcsname{48.0}
\expandafter\def\csname tn@rq3/classes@k/tablao/share_pct\endcsname{68.8}
\expandafter\def\csname tn@rq3/classes@k/tar_large/fandango\endcsname{19}
\expandafter\def\csname tn@rq3/classes@k/tar_large/tablao\endcsname{23}
\expandafter\def\csname tn@rq3/classes@k/tar_large/tablao-nopartition\endcsname{21}
\expandafter\def\csname tn@rq3/classes@k/tar_large/tablao-noturns\endcsname{20}
\expandafter\def\csname tn@rq3/classes@k/tga_large/fandango\endcsname{0}
\expandafter\def\csname tn@rq3/classes@k/tga_large/tablao\endcsname{37}
\expandafter\def\csname tn@rq3/classes@k/tga_large/tablao-nopartition\endcsname{13}
\expandafter\def\csname tn@rq3/classes@k/tga_large/tablao-noturns\endcsname{32}
\expandafter\def\csname tn@rq3/classes@k/wave_large/fandango\endcsname{2}
\expandafter\def\csname tn@rq3/classes@k/wave_large/tablao\endcsname{60}
\expandafter\def\csname tn@rq3/classes@k/wave_large/tablao-nopartition\endcsname{15}
\expandafter\def\csname tn@rq3/classes@k/wave_large/tablao-noturns\endcsname{31}
\expandafter\def\csname tn@rq3/classes@k/xml_large/fandango\endcsname{12}
\expandafter\def\csname tn@rq3/classes@k/xml_large/tablao\endcsname{28}
\expandafter\def\csname tn@rq3/classes@k/xml_large/tablao-nopartition\endcsname{20}
\expandafter\def\csname tn@rq3/classes@k/xml_large/tablao-noturns\endcsname{14}
\expandafter\def\csname tn@rq4/attribution/fandango/recovered_missing_pct\endcsname{40.7}
\expandafter\def\csname tn@rq4/attribution/fandango/recovered_seen_pct\endcsname{18.1}
\expandafter\def\csname tn@rq4/attribution/tablao-nopartition/recovered_missing_pct\endcsname{48.8}
\expandafter\def\csname tn@rq4/attribution/tablao-nopartition/recovered_seen_pct\endcsname{24.1}
\expandafter\def\csname tn@rq4/coverage/branches@k/fandango/bmp_large/other_median\endcsname{0}
\expandafter\def\csname tn@rq4/coverage/branches@k/fandango/bmp_large/tablao_median\endcsname{210}
\expandafter\def\csname tn@rq4/coverage/branches@k/fandango/cbor_large/other_median\endcsname{139}
\expandafter\def\csname tn@rq4/coverage/branches@k/fandango/cbor_large/tablao_median\endcsname{142}
\expandafter\def\csname tn@rq4/coverage/branches@k/fandango/json_large/other_median\endcsname{237}
\expandafter\def\csname tn@rq4/coverage/branches@k/fandango/json_large/tablao_median\endcsname{243}
\expandafter\def\csname tn@rq4/coverage/branches@k/fandango/png_large/other_median\endcsname{0}
\expandafter\def\csname tn@rq4/coverage/branches@k/fandango/png_large/tablao_median\endcsname{832.5}
\expandafter\def\csname tn@rq4/coverage/branches@k/fandango/tar_large/other_median\endcsname{458.5}
\expandafter\def\csname tn@rq4/coverage/branches@k/fandango/tar_large/tablao_median\endcsname{1183.5}
\expandafter\def\csname tn@rq4/coverage/branches@k/fandango/tga_large/other_median\endcsname{0}
\expandafter\def\csname tn@rq4/coverage/branches@k/fandango/tga_large/tablao_median\endcsname{162}
\expandafter\def\csname tn@rq4/coverage/branches@k/fandango/wave_large/other_median\endcsname{235}
\expandafter\def\csname tn@rq4/coverage/branches@k/fandango/wave_large/tablao_median\endcsname{449}
\expandafter\def\csname tn@rq4/coverage/branches@k/fandango/xml_large/other_median\endcsname{2224}
\expandafter\def\csname tn@rq4/coverage/branches@k/fandango/xml_large/tablao_median\endcsname{2550.5}
\expandafter\def\csname tn@rq4/gap/buckets/bytes/tablao-noturns/k/median_pts\endcsname{2.4}
\expandafter\def\csname tn@rq4/implementations/deviations@30/fandango/wins\endcsname{8}
\expandafter\def\csname tn@rq4/implementations/deviations@30/tablao-nopartition/wins\endcsname{6}
\expandafter\def\csname tn@rq4/implementations/deviations@30/tablao-noturns/pooled/losses\endcsname{31}
\expandafter\def\csname tn@rq4/implementations/deviations@30/tablao-noturns/pooled/wins\endcsname{127}
\expandafter\def\csname tn@rq4/implementations/deviations@30/tablao-noturns/wins\endcsname{4}
\expandafter\def\csname tn@rq4/implementations/novelty/mh/rr\endcsname{3.19}
\expandafter\def\csname tn@rq4/implementations/novelty/mh/rr/high\endcsname{3.47}
\expandafter\def\csname tn@rq4/implementations/novelty/mh/rr/low\endcsname{2.93}
\expandafter\def\csname tn@rq4/novelty/buckets/mh/rr\endcsname{1.55}
\expandafter\def\csname tn@rq4/readers/deviations@30/fandango/wins\endcsname{8}
\expandafter\def\csname tn@rq4/readers/deviations@30/tablao-nopartition/wins\endcsname{6}
\expandafter\def\csname tn@rq4/readers/deviations@30/tablao-noturns/pooled/losses\endcsname{38}
\expandafter\def\csname tn@rq4/readers/deviations@30/tablao-noturns/pooled/p\endcsname{\ensuremath{{<}0.001}}
\expandafter\def\csname tn@rq4/readers/deviations@30/tablao-noturns/pooled/wins\endcsname{136}
\expandafter\def\csname tn@rq4/readers/deviations@30/tablao-noturns/wins\endcsname{5}
\expandafter\def\csname tn@rq4/readers/novelty/mh/rr\endcsname{3.12}
\expandafter\def\csname tn@rq4/readers/ran\endcsname{176}
\expandafter\def\csname tn@subjects/bmp_large/declared\endcsname{64}
\expandafter\def\csname tn@subjects/bmp_large/inferred\endcsname{32}
\expandafter\def\csname tn@subjects/bmp_large/k\endcsname{64}
\expandafter\def\csname tn@subjects/bmp_large/lines\endcsname{117}
\expandafter\def\csname tn@subjects/cbor_large/declared\endcsname{32}
\expandafter\def\csname tn@subjects/cbor_large/inferred\endcsname{32}
\expandafter\def\csname tn@subjects/cbor_large/k\endcsname{32}
\expandafter\def\csname tn@subjects/cbor_large/lines\endcsname{156}
\expandafter\def\csname tn@subjects/declared/total\endcsname{385}
\expandafter\def\csname tn@subjects/implementations/max\endcsname{14}
\expandafter\def\csname tn@subjects/implementations/min\endcsname{6}
\expandafter\def\csname tn@subjects/inferred/max\endcsname{32}
\expandafter\def\csname tn@subjects/inferred/min\endcsname{20}
\expandafter\def\csname tn@subjects/inferred/total\endcsname{238}
\expandafter\def\csname tn@subjects/json_large/declared\endcsname{28}
\expandafter\def\csname tn@subjects/json_large/inferred\endcsname{32}
\expandafter\def\csname tn@subjects/json_large/k\endcsname{28}
\expandafter\def\csname tn@subjects/json_large/lines\endcsname{37}
\expandafter\def\csname tn@subjects/k/max\endcsname{73}
\expandafter\def\csname tn@subjects/k/min\endcsname{28}
\expandafter\def\csname tn@subjects/k/total\endcsname{382}
\expandafter\def\csname tn@subjects/lines/total\endcsname{1376}
\expandafter\def\csname tn@subjects/png_large/declared\endcsname{30}
\expandafter\def\csname tn@subjects/png_large/inferred\endcsname{30}
\expandafter\def\csname tn@subjects/png_large/k\endcsname{30}
\expandafter\def\csname tn@subjects/png_large/lines\endcsname{326}
\expandafter\def\csname tn@subjects/tar_large/declared\endcsname{39}
\expandafter\def\csname tn@subjects/tar_large/inferred\endcsname{32}
\expandafter\def\csname tn@subjects/tar_large/k\endcsname{39}
\expandafter\def\csname tn@subjects/tar_large/lines\endcsname{297}
\expandafter\def\csname tn@subjects/tga_large/declared\endcsname{56}
\expandafter\def\csname tn@subjects/tga_large/inferred\endcsname{28}
\expandafter\def\csname tn@subjects/tga_large/k\endcsname{56}
\expandafter\def\csname tn@subjects/tga_large/lines\endcsname{58}
\expandafter\def\csname tn@subjects/wave_large/declared\endcsname{60}
\expandafter\def\csname tn@subjects/wave_large/inferred\endcsname{20}
\expandafter\def\csname tn@subjects/wave_large/k\endcsname{60}
\expandafter\def\csname tn@subjects/wave_large/lines\endcsname{101}
\expandafter\def\csname tn@subjects/xml_large/declared\endcsname{76}
\expandafter\def\csname tn@subjects/xml_large/inferred\endcsname{32}
\expandafter\def\csname tn@subjects/xml_large/k\endcsname{73}
\expandafter\def\csname tn@subjects/xml_large/lines\endcsname{284}
\expandafter\def\csname tn@x/agreement/bmp\endcsname{0.70}
\expandafter\def\csname tn@x/agreement/cbor\endcsname{0.40}
\expandafter\def\csname tn@x/agreement/json\endcsname{0.57}
\expandafter\def\csname tn@x/agreement/png\endcsname{1.00}
\expandafter\def\csname tn@x/agreement/tar\endcsname{0.38}
\expandafter\def\csname tn@x/agreement/tga\endcsname{0.80}
\expandafter\def\csname tn@x/agreement/wave\endcsname{0.69}
\expandafter\def\csname tn@x/agreement/xml\endcsname{0.42}
\expandafter\def\csname tn@x/bugs/adam7/nopart/word\endcsname{three}
\expandafter\def\csname tn@x/bugs/archived/word\endcsname{two}
\expandafter\def\csname tn@x/bugs/bmp/Word\endcsname{Nine}
\expandafter\def\csname tn@x/bugs/bmp/word\endcsname{nine}
\expandafter\def\csname tn@x/bugs/bugs\endcsname{93}
\expandafter\def\csname tn@x/bugs/chance/word\endcsname{three}
\expandafter\def\csname tn@x/bugs/declined/word\endcsname{one}
\expandafter\def\csname tn@x/bugs/fandango/bugs\endcsname{75}
\expandafter\def\csname tn@x/bugs/fandango/missed\endcsname{21}
\expandafter\def\csname tn@x/bugs/fandango/unique\endcsname{0}
\expandafter\def\csname tn@x/bugs/fandango/vulns\endcsname{11}
\expandafter\def\csname tn@x/bugs/fixed\endcsname{23}
\expandafter\def\csname tn@x/bugs/fixed/vulns/word\endcsname{six}
\expandafter\def\csname tn@x/bugs/foreknown\endcsname{16}
\expandafter\def\csname tn@x/bugs/nopart/bugs\endcsname{81}
\expandafter\def\csname tn@x/bugs/nopart/missed\endcsname{13}
\expandafter\def\csname tn@x/bugs/nopart/missed/fandango/word\endcsname{one}
\expandafter\def\csname tn@x/bugs/nopart/unique\endcsname{0}
\expandafter\def\csname tn@x/bugs/nopart/vulns\endcsname{13}
\expandafter\def\csname tn@x/bugs/noturns/bugs\endcsname{90}
\expandafter\def\csname tn@x/bugs/noturns/missed\endcsname{3}
\expandafter\def\csname tn@x/bugs/noturns/missed/word\endcsname{three}
\expandafter\def\csname tn@x/bugs/noturns/unique\endcsname{4}
\expandafter\def\csname tn@x/bugs/noturns/vulns\endcsname{14}
\expandafter\def\csname tn@x/bugs/partition/bugs/word\endcsname{eleven}
\expandafter\def\csname tn@x/bugs/partition/defects\endcsname{12}
\expandafter\def\csname tn@x/bugs/partition/defects/Word\endcsname{Twelve}
\expandafter\def\csname tn@x/bugs/partition/exclusive/Word\endcsname{Five}
\expandafter\def\csname tn@x/bugs/partition/exclusive/word\endcsname{five}
\expandafter\def\csname tn@x/bugs/partition/peach/word\endcsname{six}
\expandafter\def\csname tn@x/bugs/partition/vulns/word\endcsname{one}
\expandafter\def\csname tn@x/bugs/peach/bugs\endcsname{31}
\expandafter\def\csname tn@x/bugs/peach/missed\endcsname{74}
\expandafter\def\csname tn@x/bugs/peach/unique\endcsname{0}
\expandafter\def\csname tn@x/bugs/peach/vulns\endcsname{2}
\expandafter\def\csname tn@x/bugs/reported\endcsname{89}
\expandafter\def\csname tn@x/bugs/tablao/bugs\endcsname{93}
\expandafter\def\csname tn@x/bugs/tablao/missed\endcsname{0}
\expandafter\def\csname tn@x/bugs/tablao/unique\endcsname{6}
\expandafter\def\csname tn@x/bugs/tablao/unique/word\endcsname{six}
\expandafter\def\csname tn@x/bugs/tablao/vulns\endcsname{14}
\expandafter\def\csname tn@x/bugs/total\endcsname{107}
\expandafter\def\csname tn@x/bugs/vulns\endcsname{14}
\expandafter\def\csname tn@x/checked/millions\endcsname{4.9}
\expandafter\def\csname tn@x/grammar/formats/word\endcsname{five}
\expandafter\def\csname tn@x/grammar/least\endcsname{20}
\expandafter\def\csname tn@x/grammar/most\endcsname{64}
\expandafter\def\csname tn@x/json300/noturns\endcsname{0.47}
\expandafter\def\csname tn@x/json300/tablao\endcsname{2.13}
\expandafter\def\csname tn@x/long/branches/bmp\endcsname{210}
\expandafter\def\csname tn@x/long/branches/png\endcsname{200.5}
\expandafter\def\csname tn@x/long/branches/tga\endcsname{47}
\expandafter\def\csname tn@x/long/branches/xml/word\endcsname{one}
\expandafter\def\csname tn@x/long/classes/gap\endcsname{14.5}
\expandafter\def\csname tn@x/long/classes/nopart\endcsname{207}
\expandafter\def\csname tn@x/long/classes/noturns\endcsname{356.5}
\expandafter\def\csname tn@x/long/classes/tablao\endcsname{371}
\expandafter\def\csname tn@x/nested/cbor\endcsname{143}
\expandafter\def\csname tn@x/nested/json\endcsname{245}
\expandafter\def\csname tn@x/nopart/png600\endcsname{12}
\expandafter\def\csname tn@x/peach/classes\endcsname{7.9}
\expandafter\def\csname tn@x/prediction/accuracy\endcsname{76.7}
\expandafter\def\csname tn@x/prediction/null\endcsname{10.2}
\expandafter\def\csname tn@x/prediction/size\endcsname{21.4}
\expandafter\def\csname tn@x/rewrites/change\endcsname{two}
\expandafter\def\csname tn@x/rewrites/runs\endcsname{30}
\expandafter\def\csname tn@x/turns/branches/ties\endcsname{four}
\expandafter\def\csname tn@x/turns/branches/wins\endcsname{four}
\expandafter\def\csname tn@x/wave/observed\endcsname{8.3}
\expandafter\def\csname tn@x/wave/predicted\endcsname{59.2}

%% file: generated/peach-branches.tex
\expandafter\def\csname tn@rq2/peach/free/branches@k/bmp_large/median\endcsname{157}
\expandafter\def\csname tn@rq2/peach/free/branches@k/cbor_large/median\endcsname{34}
\expandafter\def\csname tn@rq2/peach/free/branches@k/json_large/median\endcsname{66}
\expandafter\def\csname tn@rq2/peach/free/branches@k/png_large/median\endcsname{345}
\expandafter\def\csname tn@rq2/peach/free/branches@k/tar_large/median\endcsname{382}
\expandafter\def\csname tn@rq2/peach/free/branches@k/tga_large/median\endcsname{120}
\expandafter\def\csname tn@rq2/peach/free/branches@k/wave_large/median\endcsname{222}
\expandafter\def\csname tn@rq2/peach/free/branches@k/xml_large/median\endcsname{702.5}
\expandafter\def\csname tn@rq2/peach/free/classes@k/bmp_large/median\endcsname{6}
\expandafter\def\csname tn@rq2/peach/free/classes@k/cbor_large/median\endcsname{3}
\expandafter\def\csname tn@rq2/peach/free/classes@k/json_large/median\endcsname{1}
\expandafter\def\csname tn@rq2/peach/free/classes@k/png_large/median\endcsname{7}
\expandafter\def\csname tn@rq2/peach/free/classes@k/tar_large/median\endcsname{3}
\expandafter\def\csname tn@rq2/peach/free/classes@k/tga_large/median\endcsname{5}
\expandafter\def\csname tn@rq2/peach/free/classes@k/wave_large/median\endcsname{3}
\expandafter\def\csname tn@rq2/peach/free/classes@k/xml_large/median\endcsname{2}

%% file: sections/abstract.tex
\emph{Fuzzing} programs that take complex inputs, such as images, archives or documents, is often inefficient: their input spaces are large and heavily constrained, and most inputs are invalid or uninteresting.
Recent language-based generators use a grammar with constraints to describe a format's valid inputs, allowing them to reach deeper parser code.
Just \emph{valid}, however, is not enough.
Valid inputs can be grouped into equivalence classes according to format choices that may affect parser behavior.
Without a class target, a generator leaves each input's class to chance: common classes can repeat, rare ones may remain unseen within a finite run, and coupled constraints can make some classes especially hard to generate.
The grammar and constraints, however, already contain the distinctions behind these classes.

In this paper, we present \emph{\sbpt}, which infers the classes from the grammar and constraints alone, builds every input inside one class, and covers every class in turn.
We implement \tablao, the generation algorithm of \sbpt, on top of \fandango, a language-based generator, and evaluate it on eight formats.
At equal valid-input budgets, \tablao covers \meanbranchgainpct{} more parser branches on average than the stronger of \fandango and the fuzzer \peach, and leads both on all eight formats.
An input from a new equivalence class reaches new parser branch behavior \tn{rq4/novelty/buckets/mh/rr} times as often as an input from a class already seen.
\tablao exposed \tn{x/bugs/tablao/bugs} bugs and \tn{x/bugs/tablao/vulns} vulnerabilities in third-party readers. \tn{x/bugs/partition/exclusive/Word} bugs and \tn{x/bugs/partition/vulns/word} denial-of-service vulnerability were exposed only by partitioning.

%% file: sections/introduction.tex
\section{Introduction}\label{sec:introduction}

Programs that read structured inputs, such as images, archives or network messages, can, with a single malformed input, crash, leak data or let an attacker take control~\cite{sassaman2013security}.
\emph{Fuzzing} tests such programs automatically by running them on large numbers of generated inputs and reporting those that make them fail~\cite{zalewski2016afl,llvm2026libfuzzer,fioraldi2020afl}.
What a fuzzer finds depends largely on how it generates these inputs.
Mutation-based fuzzers start from existing inputs, change a few bytes at a time and keep the variants that reach new code~\cite{zalewski2016afl,bohme2016aflfast}.
This is cheap, but for structured inputs it is often inefficient~\cite{pham2021smart}, because a single mutated byte can break a checksum and then the parser rejects the input before it reaches deeper code.
Grammar-based fuzzers instead derive every input from a grammar, so that each one is syntactically valid~\cite{hanford1970automatic,purdom1972sentence,godefroid2008grammar}.
A grammar, however, describes only syntax.

Recent approaches turn to \emph{language-based fuzzing}~\cite{acmdom2024}. These fuzzers generate inputs from a \emph{language specification}, a formal description of the inputs that a program should accept.
Such a specification links grammar rules, which cover the syntactic properties of the input language, with constraints, which cover its semantic properties, such as a length that matches its data or a checksum computed over it.
Consider testing a PNG decoder with images generated from the PNG specification excerpted in \cref{fig:png-spec}.
The header holds a color type, a bit depth and an interlace method, and the specification allows each color type only some bit depths~\cite{w3c2025png}.
These combinations require different decoding work, from one-bit palette indices to sixteen-bit samples and seven-pass interlacing.

\input{figures/png-combined-columns}

However, generating valid inputs alone does not ensure diversity among them.
Different valid inputs can exercise different parser code.
Repeatedly generating the same kind may leave parts of the parser untested.
To cover these differences systematically, \emph{partition testing} suggests dividing the input domain into \emph{equivalence classes} and taking inputs from each class~\cite{weyuker1991analyzing,hamlet1990partition}.
Consider a generator that does not aim at any class.
A simulated draw of 90 inputs (\cref{fig:population}a) shows that the eight classes of 8 and 16 bits without a palette or interlacing get an allocation of 43 inputs, and four classes get none, while \emph{partition testing}, which takes the classes in turns, gives every class three (\cref{fig:population}b).
For PNG, the 15 allowed pairs of color type and bit depth, each with and without interlacing, are 30 equivalence classes that a tester would want to cover.
They correspond to the 30 basic and interlaced images of PngSuite, a PNG test suite~\cite{vanschaik2011pngsuite}.

In this paper, we present \emph{\sbpt}, which infers categories and classes from the specification, builds each input inside one class, and takes classes in turns.
These \emph{inferred classes} partition derivations, and adaptive random testing~\cite{chen2004adaptive} chooses among candidates within each class.
Our prototype, \tablao\footnote{In Spanish culture, a \emph{tablao} is a venue where flamenco is danced. \tablao sets up each class of the partition as such a stage, on which \fandango, itself a flamenco dance, performs.}, builds on \fandango's engine~\cite{amaya2025fandango}, replacing only the generation algorithm.

We evaluate \tablao on eight formats against \fandango and \peach~\cite{peach2021docs}.
With at most \tn{subjects/k/max} valid inputs per format, \tablao reaches \tn{rq3/classes@k/tablao/share_pct}\% of the equivalence classes observed in our experiments, compared with \tn{rq3/classes@k/fandango/share_pct}\% for \fandango and \tn{x/peach/classes}\% for \peach.
We show that inputs from new equivalence classes are more likely to reach new parser code, making class coverage a useful black-box signal of code coverage.
At the same valid-input budget, \tablao covers up to \maxbranchgainpct{} more parser branches than the stronger of \fandango and \peach on each format, and leads both on all eight.

Partitioning raises class coverage from \tn{rq3/classes@k/tablao-nopartition/share_pct}\% to \tn{rq3/classes@k/tablao-noturns/share_pct}\% at the same input budget, in two ways: it selects classes that whole-domain generation neglects, and it makes constrained PNG and BMP inputs buildable, since fixing class choices turns conditional constraints, such as PNG's palette size, into fields that \tablao computes directly.
Taking classes in turns brings diverse inputs and parser-code gains earlier and more consistently than the baselines, which often repeat common classes and miss rare ones.
\tablao found \tn{x/bugs/tablao/bugs} bugs and \tn{x/bugs/tablao/vulns} vulnerabilities; \tn{x/bugs/partition/exclusive/word} bugs and \tn{x/bugs/partition/vulns/word} denial-of-service vulnerability were exposed only by partitioned generation.
Format implementations and third-party readers disagree earlier on \tablao's inputs than on the baselines'.
We contribute:
\begin{description}
\item[Inferring feasible input classes.]
We infer categories from grammar alternatives and constraint cases, then use partial evaluation to exclude impossible combinations.
\item[Constructing inputs within classes.]
Fixing an equivalence class's choices simplifies conditional constraints and reduces the generation search.
On PNG and BMP, this makes valid inputs practical to build where whole-domain generation produces few or none.
\item[Systematic coverage of equivalence classes.]
We build each input inside one class and take the classes in turns, so a rare class gets a turn as early as a common one.
\item[Equivalence-class coverage as a signal of new code.]
We show that classes reflect parser behavior: inputs closest in parser-branch coverage tend to share a class, and inputs from new classes more often reach new branches.
\end{description}

%% file: figures/png-combined-columns.tex
\begin{figure*}[t]
\centering
\lstdefinelanguage{PNGExcerpt}{morekeywords={where},morestring=[b]',morecomment=[l]{\#},sensitive=true}
\lstdefinestyle{pngspec}{
  language=PNGExcerpt,
  basicstyle=\ttfamily\footnotesize,
  keywordstyle=\color{basecolor!75!black}\bfseries,
  stringstyle=\color{classdark},
  commentstyle=\color{grammarlogic!75!black},
  moredelim=**[s][\color{grammarnonterm}]{<}{>},
  literate={|}{{\textcolor{classdark}{\bfseries|}}}1,
  backgroundcolor=\color{accent!7},
  rulecolor=\color{grammarnonterm!70},
  frame=single,framerule=.5pt,framesep=3pt,
  xleftmargin=2pt,xrightmargin=2pt,
  columns=fullflexible,keepspaces=true,showstringspaces=false,
  breaklines=true,breakatwhitespace=true,breakindent=1.5em,
  aboveskip=0pt,belowskip=0pt
}
\noindent\begin{minipage}[t]{0.69\textwidth}
\vspace{0pt}
\begin{lstlisting}[style=pngspec]
<ihdr>        ::= <ihdr_len> b'IHDR' <ihdr_data> <ihdr_crc>
<ihdr_data>   ::= <width> <height> <bit_depth> <colour_type> <compression> <filter_method> <interlace>
<bit_depth>   ::= b'\x01' | b'\x02' | b'\x04' | b'\x08' | b'\x10'
<colour_type> ::= b'\x00' | b'\x02' | b'\x03' | b'\x04' | b'\x06'
<interlace>   ::= b'\x00' | b'\x01'
# The header length and CRC must match its data.
where <ihdr_len> == len(bytes(<ihdr_data>)).to_bytes(4, 'big')
where <ihdr_crc> == zlib.crc32(b'IHDR' + bytes(<ihdr_data>)).to_bytes(4, 'big')
where bytes(<bit_depth>)[0] in {
    0: (1, 2, 4, 8, 16),  # gray
    2: (8, 16),           # RGB
    3: (1, 2, 4, 8),      # indexed
    4: (8, 16),           # gray with alpha
    6: (8, 16)            # RGBA
}[bytes(<colour_type>)[0]]
# Indexed images need a palette; gray images have none.
<palette>   ::= <plte>? | <one_entry_plte>
<plte>      ::= <plte_len> b'PLTE' <plte_data> <plte_crc>
<plte_data> ::= <rgb>{1,256}
# In "A if B else C", use A when B holds and C otherwise.
where ((len(bytes(<palette>)) > 0) if bytes(<colour_type>) == b'\x03'
       else ((len(bytes(<palette>)) == 0) if bytes(<colour_type>) in (b'\x00', b'\x04')
             else True))
where ((len(bytes(<plte_data>)) == 3 * 2 ** bytes(<bit_depth>)[0]) if bytes(<colour_type>) == b'\x03'
       else True)
\end{lstlisting}
\end{minipage}\hfill
\begin{minipage}[t]{0.29\textwidth}
\vspace{0pt}
\centering
\begin{tikzpicture}[x=1cm, y=1cm, font=\tiny,
  cell/.style={draw=classdark, line width=0.3pt},
  column/.style={draw=classdark, line width=0.8pt},
  none/.style={inner sep=0pt, text=basecolor, font=\tiny\bfseries},
  ctype/.style={anchor=south, inner sep=1.5pt, text=grammarnonterm},
  title/.style={anchor=south, font=\scriptsize, inner sep=1pt}]
\def\pw{0.92}\def\ph{0.46}\def\psep{3.0}
\def\phalf#1#2#3#4{%
  \ifnum#4=0
    \filldraw[cell, fill=white] (#2,#3) rectangle ++(\pw/2,-\ph);
    \node[none] at ({#2+\pw/4},{#3-\ph/2}) {0};
  \else
    \filldraw[cell, fill=classfill!30] (#2,#3) rectangle ++(\pw/2,-\ph);
    \foreach \pk in {1,...,#4} {
      \pgfmathsetmacro{\pdx}{0.07+0.16*mod(\pk-1,3)}
      \pgfmathsetmacro{\pdy}{0.07+0.12*floor((\pk-1)/3)}
      \fill[#1] ({#2+\pdx},{#3-\pdy}) circle (0.8pt);}
  \fi}
\def\popcells{0/0/5/2, 0/1/6/3, 0/2/6/1, 0/3/3/0, 0/4/1/1, 1/0/4/2, 1/1/7/5,
  2/1/4/1, 2/2/2/0, 2/3/2/0, 2/4/1/0, 3/0/7/3, 3/1/5/6, 4/0/2/1, 4/1/7/3}
\def\popcolumns{0/0/5, 1/0/2, 2/1/5, 3/0/2, 4/0/2}
\foreach \pc/\pr/\pa/\pb in \popcells {
  \phalf{basecolor}{\pc*\pw}{-\pr*\ph}{\pa}
  \phalf{basecolor}{\pc*\pw+\pw/2}{-\pr*\ph}{\pb}
  \phalf{tablaocolor}{\pc*\pw}{-\psep-\pr*\ph}{3}
  \phalf{tablaocolor}{\pc*\pw+\pw/2}{-\psep-\pr*\ph}{3}
}
\foreach \pc/\pa/\pb in \popcolumns {
  \draw[column] (\pc*\pw,-\pa*\ph) rectangle ++(\pw,{-(\pb-\pa)*\ph});
  \draw[column] (\pc*\pw,{-\psep-\pa*\ph}) rectangle ++(\pw,{-(\pb-\pa)*\ph});
}
\foreach \poff in {0,\psep} {
  \foreach \pc/\pname in {0/gray, 1/RGB, 2/indexed, 3/gray$+\alpha$, 4/RGBA} {
    \node[ctype] at ({\pc*\pw+\pw/2},{-\poff}) {\pname};
  }
  \foreach \pr/\pdepth in {0/16, 1/8, 2/4, 3/2, 4/1} {
    \node[text=classdark] at ({5*\pw+0.16},{-\poff-(\pr+0.5)*\ph}) {\pdepth};
  }
  \node[ctype, text=classdark] at ({5*\pw+0.16},{-\poff}) {bits};
}
\node[title] at ({2.5*\pw},0.27) {\textbf{(a)} 90 inputs at random};
\node[title] at ({2.5*\pw},{-\psep+0.27}) {\textbf{(b)} 90 inputs in turns};
\end{tikzpicture}
\par\vspace{1pt}
\begin{tikzpicture}
\begin{axis}[scale only axis, width=\linewidth-0.6cm, height=2.03cm,
  xmin=0, xmax=90, ymin=0, ymax=30, xtick={0,30,90}, ytick={0,15,30},
  tick label style={font=\tiny, inner sep=1pt}, major tick length=1.5pt,
  axis line style={grammarlogic, line width=0.3pt}, tick style={grammarlogic, line width=0.3pt},
  xlabel={inputs}, xlabel style={font=\tiny, inner sep=1pt, yshift=3pt}, clip=false]
\draw[grammarlogic, densely dotted, line width=0.3pt] (axis cs:30,0) -- (axis cs:30,30);
\addplot[tablaocolor, thick] coordinates {(0,0) (30,30) (90,30)};
\addplot[basecolor, thick, const plot] coordinates {(0,0) (1,1) (2,2) (3,3) (4,4) (6,5) (7,6)
  (8,7) (9,8) (10,9) (12,10) (13,11) (16,12) (17,13) (19,14) (21,15) (25,16) (26,17) (28,18)
  (31,19) (32,20) (44,21) (46,22) (50,23) (62,24) (63,25) (69,26) (90,26)};
\fill[basecolor] (axis cs:30,18) circle (1.2pt);
\node[font=\tiny, text=basecolor, anchor=north west, inner sep=1pt] at (axis cs:30,18) {18};
\node[font=\tiny, text=tablaocolor, anchor=south east, inner sep=1pt] at (axis cs:90,30) {turns: 30};
\node[font=\tiny, text=basecolor, anchor=north east, inner sep=1pt] at (axis cs:90,26) {random: 26};
\node[rotate=90, font=\tiny, anchor=south, inner sep=1pt] at (rel axis cs:0,0.5)
  [xshift=-0.35cm] {classes};
\node[anchor=south, font=\scriptsize, inner sep=1pt] at (rel axis cs:0.5,1) [yshift=2pt]
  {\textbf{(c)} classes covered};
\end{axis}
\end{tikzpicture}
\end{minipage}
\caption{From a PNG specification to equivalence-class coverage. The grammar alternatives and depth constraint in the excerpt leave 30 valid combinations of color type, bit depth and interlacing. Each half-cell in the grids represents one equivalence class and each dot one input: 90 inputs drawn (a) without targeting classes; (b) taken in turns; (c) the class reach accumulated.}
\label{fig:png-spec}\label{fig:population}
\end{figure*}
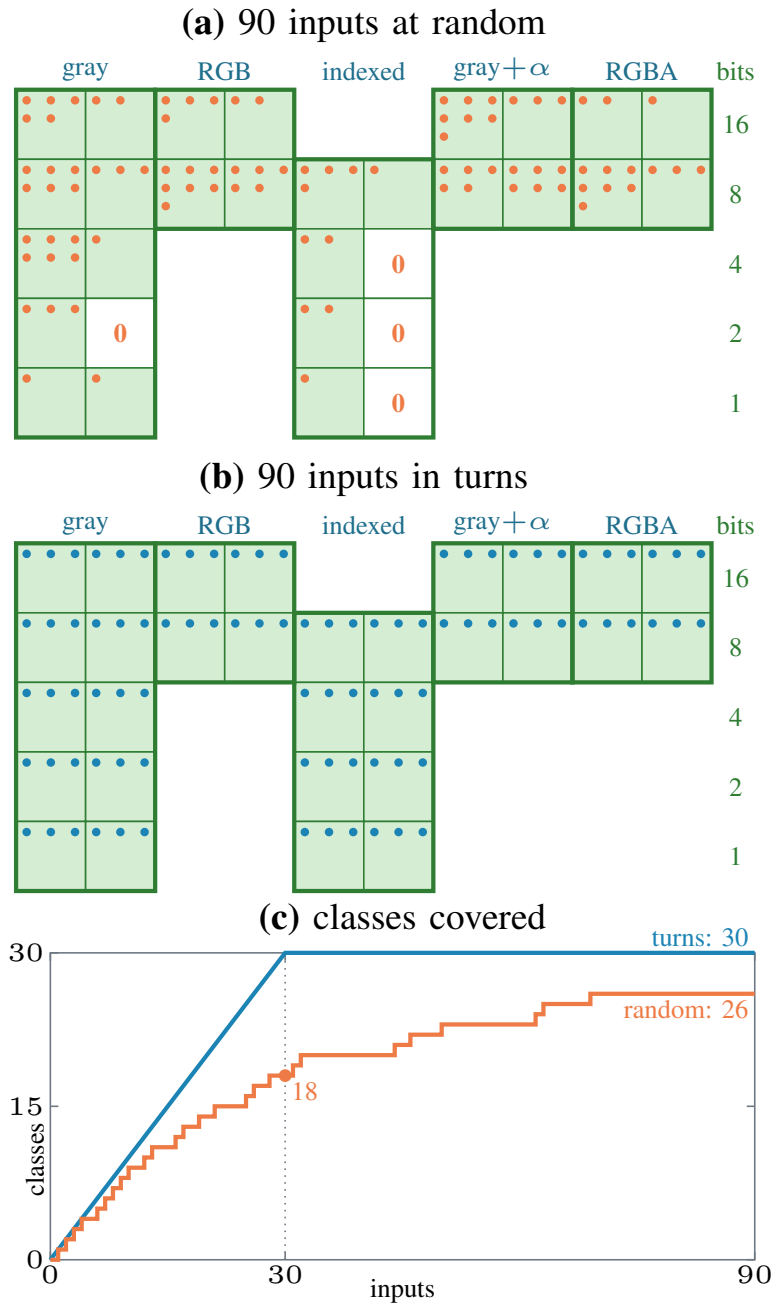

%% file: sections/background.tex
\section{Background}\label{sec:background}

When a program parses complex inputs, random or mutated bytes rarely pass its syntax checks.
To reach deeper code, a fuzzer must generate inputs in the program's input language.

\subsection{Grammars and Specifications}\label{subsec:grammar-fuzzing}\label{subsec:spec-generation}

Grammar-based fuzzers derive every input from a context-free grammar, which makes every input well-formed~\cite{hanford1970automatic,purdom1972sentence,havrikov2019systematically}.
At each nonterminal, they pick one of its alternatives, often at random.
A well-formed input, however, is not yet valid, because grammar productions alone do not express that a declared length matches its payload~\cite{dutra2024formatfuzzer}.
\input{figures/pipeline}

A language-based specification adds these rules to the grammar as \emph{constraints}, predicates over an input's \emph{derivation tree}, whose leaves spell its bytes~\cite{steinhofel2023input}.
In PNG (\cref{fig:png-spec}), they tie the header's length and CRC-32 to its data and state the depth rule.
An input is \emph{valid} when one of its trees satisfies every constraint, and the valid inputs form the \emph{valid input domain}.

\subsection{Solving and Searching for Valid Inputs}\label{subsec:solving}

Generators make the constraints hold either by solving them or by searching for a tree that satisfies them.
\isla solves them with the Z3 SMT solver~\cite{steinhofel2023input}, which can be expensive for large or intricate constraints~\cite{amaya2025fandango}.
\fandango avoids this cost by evolving a population of trees with mutation and crossover, keeping the trees that satisfy the most constraints until all hold~\cite{amaya2025fandango}.
Evolutionary search can converge prematurely~\cite{amaya2025fandango,squillero2016divergence}.
\fandango's default fitness also rewards grammar coverage~\cite{fandango2026docs}, which encourages structural diversity but does not ensure coverage of constraint-defined classes.

\subsection{Partition Testing and Random Testing}\label{subsec:partition-testing}\label{subsec:coupon}

To target those classes directly, \emph{partition testing} divides the input domain into subdomains and takes tests from each~\cite{weyuker1991analyzing}.
These subdomains form a \emph{partition} when they are disjoint and cover the domain~\cite{hamlet1990partition}.
A partition defines \emph{equivalence classes}: two inputs are equivalent when they belong to the same subdomain. Testers choose the subdomains, expecting their inputs to be handled similarly~\cite{myers1979art}.
The category-partition method makes this choice systematic~\cite{ostrand1988category}.
The tester lists the \emph{categories} of an input, the characteristics that affect how it is processed, and the \emph{choices} of each, and marks the combinations of choices that cannot occur.
Every combination left is a \emph{test frame}, and yields one test.

\emph{Random testing}, a simple and surprisingly effective alternative that needs no classes, draws inputs independently from a fixed distribution over the whole valid domain~\cite{duran1984evaluation,hamlet1990partition}.
Under such a distribution, an input belongs to class $K_i$ with probability $p_i$, which we call its \emph{natural odds}.

How many independent draws are needed before every class has appeared is described by the \emph{coupon collector's problem}~\cite{flajolet1992birthday,arcuri2012random}.
Even if PNG's 30 equivalence classes were equally likely, such a sampler would need about 120 inputs on average to see each once, because later draws mostly repeat classes already seen.
Uneven odds increase the wait for rare classes: if interlaced indexed one-bit images occur once in every 200 draws, that class alone takes 200 draws on average.
Taking the classes in turns removes this wait, provided the generator can build an input in each class.

\subsection{Building and Sampling Within Equivalence Classes}\label{subsec:art}

Classical analyses compare how tests are allocated across classes, without modelling the work of generating a valid input in each~\cite{weyuker1991analyzing,hamlet1990partition,chen1994relationship}.
Coupled constraints can make a class hard to reach within a budget; a generator can also assign it zero sampling probability.
Fixing an indexed-color class in our PNG specification makes a palette mandatory (\cref{fig:png-spec}).
Once its palette alternative is chosen, its length can be computed; other constraints may still require search.

Inside a class, \emph{adaptive random testing} (ART) can draw a few random candidates and run the one farthest from the tests so far~\cite{chen2004adaptive,huang2021survey}.
Its distance calculations can make it slower than random testing even when it finds a failure with fewer tests~\cite{arcuri2011illusion}, and over the whole domain, ART does not reliably bring a rare class early because its candidates follow the class's natural odds.
But together, turns bring rarely sampled classes forward, while ART can spread tests within the selected class.

%% file: figures/pipeline.tex
\begin{figure*}[t]
\centering
\begin{adjustbox}{max width=\textwidth}
\begin{tikzpicture}[x=1cm, y=1cm, >=Stealth,
  panel/.style={draw=grammarnonterm, rounded corners=3pt, fill=accent!10, line width=0.5pt},
  title/.style={font=\footnotesize\bfseries, anchor=north},
  num/.style={circle, draw=grammarnonterm, fill=white, inner sep=0.7pt,
    font=\scriptsize\bfseries, text=grammarnonterm},
  lab/.style={font=\scriptsize\itshape, text=black!65, inner sep=0.5pt},
  chip/.style={draw=classdark, fill=classfill!35, rounded corners=1pt, inner sep=0.8pt,
    font=\scriptsize, anchor=west},
  field/.style={draw=grammarlogic, line width=0.3pt, minimum height=2.8mm, inner sep=0pt,
    font=\scriptsize, anchor=west},
  fclass/.style={field, fill=classfill!45},
  fcomp/.style={field, fill=tablaocolor!22},
  flow/.style={->, thick, grammarnonterm}]
\def\pw{4.0}\def\ph{3.5}\def\pg{0.52}
\foreach \i/\t in {0/Categories, 1/Classes, 2/Construction, 3/Turns} {
  \draw[panel] ({\i*(\pw+\pg)},0) rectangle ++(\pw,-\ph);
  \node[title] at ({\i*(\pw+\pg)+\pw/2},-0.07) {\t};
}
\foreach \i/\n in {0/2, 1/3, 2/4, 3/5}
  \node[num] at ({\i*(\pw+\pg)+0.2},-0.2) {\n};
\foreach \i in {1,...,3}
  \draw[flow] ({\i*(\pw+\pg)-\pg+0.05},{-\ph/2}) -- ({\i*(\pw+\pg)-0.05},{-\ph/2});
\draw[densely dashed, grammarnonterm, rounded corners=4pt]
  (-0.12,0.36) rectangle ({4*\pw+3*\pg+0.12},{-\ph-0.12});
\node[font=\scriptsize\bfseries, anchor=south, fill=white, inner sep=1pt]
  at ({2*\pw+1.5*\pg},0.24) {\Sbpt};
\node[font=\scriptsize\bfseries, anchor=west, text=grammarnonterm]
  at (0.16,0.67) {Input: specification (\cref{fig:png-spec})};
\node[font=\scriptsize\bfseries, anchor=east, text=grammarnonterm]
  at ({4*\pw+3*\pg-0.16},0.67) {Output: valid test inputs};

\begin{scope}[shift={(0,0)}]
\node[lab, anchor=west] at (0.16,-0.55) {color type};
\node[chip] (c1) at (0.16,-0.82) {gray};
\node[chip, right=1pt of c1] (c2) {RGB};
\node[chip, right=1pt of c2] (c3) {indexed};
\node[chip, right=1pt of c3] (c4) {gray+$\alpha$};
\node[chip, right=1pt of c4] (c5) {RGBA};
\node[lab, anchor=west] at (0.16,-1.95) {bit depth};
\node[chip] (d1) at (0.16,-2.22) {1};
\node[chip, right=1pt of d1] (d2) {2};
\node[chip, right=1pt of d2] (d3) {4};
\node[chip, right=1pt of d3] (d4) {8};
\node[chip, right=1pt of d4] (d5) {16};
\node[lab, anchor=west] at (0.16,-1.25) {interlace method};
\node[chip] (i1) at (0.16,-1.52) {none};
\node[chip, right=1pt of i1] (i2) {Adam7};
\node[lab, anchor=west, align=left] at (0.16,-2.68) {three categories, twelve choices};
\end{scope}

\begin{scope}[shift={({\pw+\pg},0)}]
\def\cw{0.66}\def\ch{0.32}\def\gx{0.38}\def\gy{-0.82}
\foreach \c/\lbl in {0/gray, 1/RGB, 2/idx, 3/g+$\alpha$, 4/RGBA}
  \node[font=\scriptsize, text=grammarnonterm, anchor=south, inner sep=1pt]
    at ({\gx+(\c+0.5)*\cw},{\gy}) {\lbl};
\foreach \r/\d in {0/16, 1/8, 2/4, 3/2, 4/1}
  \node[font=\scriptsize, text=classdark, anchor=east, inner sep=1pt]
    at ({\gx},{\gy-(\r+0.5)*\ch}) {\d};
\foreach \layer/\dx/\shade in {1/0.08/18, 0/0/45} {
  \foreach \c/\r/\ok in {0/0/1, 0/1/1, 0/2/1, 0/3/1, 0/4/1, 1/0/1, 1/1/1, 1/2/0, 1/3/0, 1/4/0,
      2/0/0, 2/1/1, 2/2/1, 2/3/1, 2/4/1, 3/0/1, 3/1/1, 3/2/0, 3/3/0, 3/4/0,
      4/0/1, 4/1/1, 4/2/0, 4/3/0, 4/4/0} {
    \ifnum\ok=1
      \filldraw[draw=classdark, line width=0.3pt, fill=classfill!\shade]
        ({\gx+\dx+\c*\cw},{\gy-\dx-\r*\ch}) rectangle ++(\cw,-\ch);
    \else
      \filldraw[draw=black!25, line width=0.3pt, fill=white]
        ({\gx+\dx+\c*\cw},{\gy-\dx-\r*\ch}) rectangle ++(\cw,-\ch);
      \ifnum\layer=0
        \draw[black!35, line width=0.3pt] ({\gx+\c*\cw+0.12},{\gy-\r*\ch-0.06})
          -- ++(0.18,-0.15) ({\gx+\c*\cw+0.30},{\gy-\r*\ch-0.06}) -- ++(-0.18,-0.15);
      \fi
    \fi
  }
}
\draw[tablaocolor, line width=0.9pt] ({\gx+2*\cw},{\gy-3*\ch}) rectangle ++(\cw,-\ch);
\node[lab, anchor=west, align=left] at (0.16,-2.98)
  {20 of 50 combinations excluded:\\30 disjoint equivalence classes};
\end{scope}

\begin{scope}[shift={({2*(\pw+\pg)},0)}]
\def\fw{0.33}
\node[lab, anchor=west] at (0.16,-0.55) {indexed, depth 2, no interlacing};
\node[fcomp, minimum width=\fw cm] (h1) at (0.16,-0.85) {13};
\node[field, minimum width=1.2*\fw cm, right=0pt of h1] (h2) {IHDR};
\node[field, minimum width=\fw cm, right=0pt of h2] (h3) {w};
\node[field, minimum width=\fw cm, right=0pt of h3] (h4) {h};
\node[fclass, minimum width=\fw cm, right=0pt of h4] (h5) {2};
\node[fclass, minimum width=\fw cm, right=0pt of h5] (h6) {idx};
\node[fclass, minimum width=1.2*\fw cm, right=0pt of h6] (h7) {none};
\node[fcomp, minimum width=\fw cm, right=0pt of h7] (h8) {crc};
\node[fcomp, minimum width=\fw cm] (p1) at (0.16,-1.3) {12};
\node[field, minimum width=1.2*\fw cm, right=0pt of p1] (p2) {PLTE};
\node[field, minimum width=4*\fw cm, right=0pt of p2] (p3) {four entries};
\node[fcomp, minimum width=\fw cm, right=0pt of p3] (p4) {crc};
\node[fcomp, minimum width=\fw cm] (q1) at (0.16,-1.75) {len};
\node[field, minimum width=1.2*\fw cm, right=0pt of q1] (q2) {IDAT};
\node[field, minimum width=4*\fw cm, right=0pt of q2] (q3) {2-bit indices};
\node[fcomp, minimum width=\fw cm, right=0pt of q3] (q4) {crc};
\foreach \y/\s/\t in {-2.2/fclass/fixed by the class, -2.48/fcomp/computed from other fields,
    -2.76/field/drawn} {
  \node[\s, minimum width=2.5mm] at (0.16,\y) {};
  \node[lab, anchor=west] at (0.48,\y) {\t};
}
\end{scope}

\begin{scope}[shift={({3*(\pw+\pg)},0)}]
\def\sw{0.27}
\node[lab, anchor=west] at (0.16,-0.55) {test inputs: one class each};
\foreach \k/\c/\s in {1/gray/45, 2/RGB/45, 3/idx/45, 4/g+$\alpha$/45, 5/RGBA/45,
    6/gray/18, 7/RGB/18, 8/idx/18, 9/g+$\alpha$/18, 10/RGBA/18} {
  \filldraw[draw=classdark, line width=0.3pt, fill=classfill!\s]
    ({0.16+(\k-1)*\sw},-0.72) rectangle ++(\sw,-0.27);
  \node[font=\scriptsize] at ({0.16+(\k-0.5)*\sw},-0.855) {\k};
}
\node[lab, anchor=west] at (0.16,-1.15) {five color types, then with Adam7};
\draw[draw=classdark, fill=classfill!12, rounded corners=2pt] (0.16,-1.38) rectangle (3.80,-2.82);
\foreach \x/\y in {0.55/-1.65, 0.85/-2.25, 1.35/-1.9, 0.5/-2.4} \fill[black!55] (\x,\y) circle (1.2pt);
\foreach \x/\y in {1.0/-1.6, 1.25/-2.35, 0.75/-1.95} \draw[black!55, line width=0.4pt] (\x,\y) circle (1.4pt);
\fill[tablaocolor] (3.25,-1.75) circle (1.6pt);
\draw[tablaocolor, densely dashed, line width=0.4pt] (3.25,-1.75) -- (1.35,-1.9);
\node[lab, anchor=east] at (3.67,-2.55) {farthest candidate};
\node[lab, anchor=west] at (0.16,-3.20) {ART inside one class};
\end{scope}
\end{tikzpicture}
\end{adjustbox}
\caption{\Sbpt on PNG. Step~1 is the specification excerpt in \cref{fig:png-spec}.
(2)~The inference reads its categories and choices.
(3)~Their combinations, minus the 20 that the depth rule excludes, are 30 disjoint equivalence classes, drawn as one grid per interlace method.
(4)~Inside a class, an input is built with the choices fixed and its lengths, checksums and palette size computed.
(5)~The first ten test inputs come from distinct classes; inside a class, adaptive random testing keeps the draw farthest from the class's earlier inputs.}
\label{fig:pipeline}
\end{figure*}
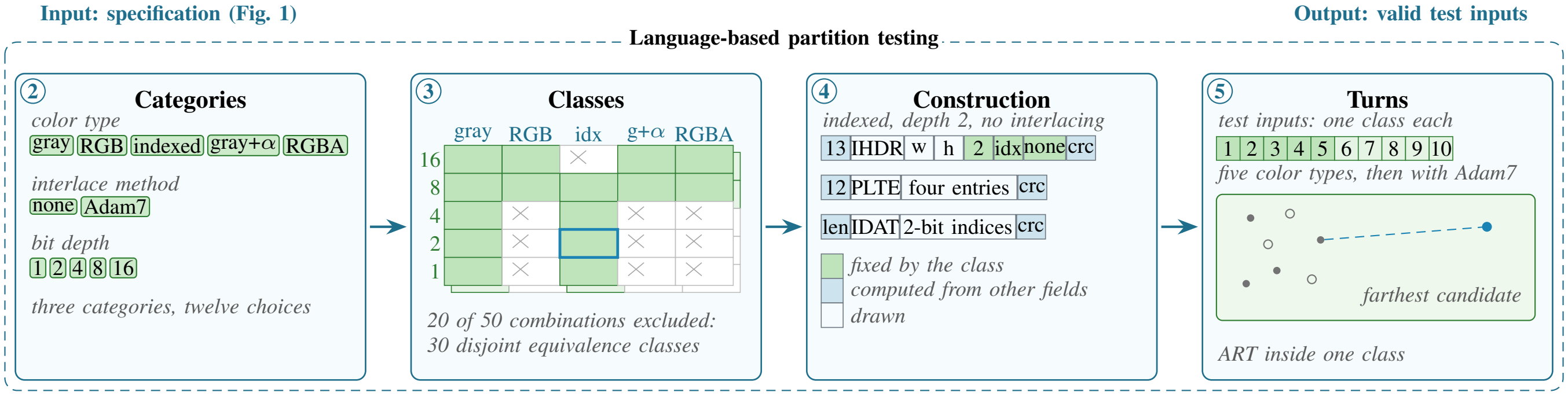

%% file: sections/approach.tex
\section{Language-Based Partition Testing}\label{sec:approach}

\emph{\Sbpt} groups the valid inputs described by a language-based specification into classes and generates from each class in turn.
\Cref{fig:pipeline} illustrates the pipeline on PNG, and the following subsections describe it.

\subsection{Specifications}\label{subsec:specs}

A language-based specification describes valid inputs with a grammar and constraints.
A grammar uses \emph{nonterminals} to name parts of an input and rules to specify how they fit together.
A \emph{derivation tree} records which grammar rules built an input; we call each occurrence of a nonterminal in that tree a \emph{field}.
A grammar rule can offer alternatives, repeat a part, or make one optional.
Constraints relate fields, for example by requiring a length to match its data or a checksum to match the bytes it covers.
We write $L = (G, C)$ for a specification with context-free grammar $G$ and constraints $C$.
$T_V$ is the set of derivation trees whose inputs satisfy all the constraints.

In \cref{fig:png-spec}, the grammar gives \gnt{<colour\_type>} five alternatives and makes \gnt{<palette>} optional. The constraints require the header's length and CRC-32 to match its bytes.
The depth rule is another constraint, one that relates the color type to the bit depth.
Writing $D(c)$ for the bit depths allowed by color type $c$, the rule is:
\begin{equation}
\begin{aligned}
  & \text{\gnt{<bit\_depth>}} \in D(\text{\gnt{<colour\_type>}}), \text{ where}\\
  & D(\text{gray}) = \{1, 2, 4, 8, 16\},\ D(\text{indexed}) = \{1, 2, 4, 8\},\\
  & D(c) = \{8, 16\} \text{ for every other color type } c.
\end{aligned}
\label{eq:depth}
\end{equation}
In words, a valid gray PNG image may use bit depth 1, 2, 4, 8 or 16; an indexed one may use 1, 2, 4 or 8; and any other color type may use only 8 or 16.
An indexed image at depth 16 is therefore invalid, although the grammar allows it.

\subsection{Categories}\label{subsec:categories}

A \emph{category} is a characteristic of a valid input that takes one of a few values, and each value is a \emph{choice}.
The specification can express these choices as grammar alternatives or as cases of a constraint.
If constraint cases overlap, the first satisfied case determines the choice.
Formally, a category of $L$ assigns one choice to every valid derivation tree:
\begin{definition}[Category]\label{def:category}
A \emph{category} of $L$ is a function $\kappa \colon T_V \to \{1, \dots, m\}$ derived from a choice in the specification, and each value $j$ is a \emph{choice} of $\kappa$.
\end{definition}
A rule used once gives one choice directly.
If a choice appears several times or only in some trees, its category must assign one value to the whole tree, possibly \emph{not applicable}.
A choice inside a function that a constraint calls is unavailable to the inference unless its field has a few literal values.
Alternatives that can derive the same bytes are left unsplit.
\label{subsec:guideline}%

In \cref{fig:png-spec}, every PNG has one color type, one interlace method and one bit depth.
Their grammar rules give three categories with five, two and five choices, respectively (\cref{fig:pipeline}, panel~2).
The depth rule restricts which of those choices can occur together and adds no category.
The palette forms no category because its alternatives can derive the same bytes.

\subsection{Classes}\label{subsec:classes}

To form classes, we combine the categories' choices.
A \emph{full combination} fixes one choice of each category, as a test frame does.
For categories $\kappa_1, \dots, \kappa_n$ and chosen values $v_1, \dots, v_n$, its class is the set of valid trees with those choices:
\begin{equation}
  K = \{\, t \in T_V \mid \kappa_1(t) = v_1 \wedge \dots \wedge \kappa_n(t) = v_n \,\}.
  \label{eq:class}
\end{equation}
Two valid trees are equivalent when all categories give them the same choices. The nonempty sets in \cref{eq:class} are their equivalence classes and partition the valid derivation trees.
If the same bytes have different derivation trees, this also partitions byte strings only when those trees agree on their choices.
Some combinations are impossible and must not take a turn.
For a class $K$ and a constraint $c$, let $c|_K$ be $c$ with every part that $K$ fixes replaced by its value, the \emph{partial evaluation}~\cite{jones1993partial} of $c$ over $K$.
The inference drops $K$ when some $c|_K$ is false, which proves that $K$ is empty.

A \emph{class budget} limits how many classes can take turns.
If the feasible full combinations exceed it, we rank the categories and keep earlier choices separate while merging some later choices into larger classes.
We try to keep a class for each feasible pair of choices within the budget, a form of pairwise combination~\cite{lei1998ipo}.
The other choices share a \emph{rest class} within each earlier class. Merging therefore loses no valid combination.
If a category cannot fit even with such merges, it is \emph{blocked}, meaning that its choices vary inside the classes.

In PNG, color type, interlace method and bit depth give $5 \cdot 2 \cdot 5 = 50$ full combinations.
For example, indexed color at depth 2 without interlacing is one combination.
The depth rule of \cref{eq:depth} makes indexed color at depth 16 impossible, because $c|_K$ becomes $16 \in \{1, 2, 4, 8\}$, which is false.
It rules out 20 combinations and leaves 30 classes (\cref{fig:pipeline}, panel~3).

\subsection{Construction}\label{subsec:construction}

Inside a class, many fields no longer need to be searched for, because the class fixes them or the constraints compute them.
The \emph{class specification} $L_K = (G_K, C_K)$ enforces the choices of $K$.
Its grammar $G_K$ restricts alternatives fixed by $K$, while $C_K$ contains the remaining choice conditions and the partially evaluated constraints $c|_K$.
Every tree derived by $G_K$ that satisfies $C_K$ is therefore valid and belongs to $K$.

\begin{definition}[Computed field]\label{def:determined}
A field $f$ is \emph{computed} in $K$ if $C_K$ contains an equation $f = g(f_1, \dots, f_\ell)$, where $g$ is a function of the specification and no source $f_i$ depends on $f$.
\end{definition}

In words, the class computes such a field from fields that do not depend on it, as a length is computed from its data.
Lengths, checksums and offsets are computed when the class specification determines them, and so are fields that folding fixes to a constant.
Construction then proceeds in three steps: derive a skeleton from $G_K$, fill the free fields from their domains, and fill the computed fields in the order of their dependencies.
Constraints that cannot be computed this way remain \emph{residual} and require a solver.
The procedure is the same for frequent and rare classes.

For PNG, the indexed-color class keeps only the indexed alternative of \gnt{<colour\_type>}, and the palette rule of \cref{fig:png-spec} requires a palette.
At depth 2 without interlacing (\cref{fig:pipeline}, panel~4), $L_K$ fixes those three header choices, draws fields such as width and height, and computes a palette length of twelve bytes and the header's length and CRC-32.
No PNG constraint remains residual.
An interlaced, indexed one-bit image follows the same steps as an eight-bit RGB image.

\subsection{Turns}\label{subsec:turns}

We favor breadth across classes with round-robin scheduling: each \emph{round} gives every active class one turn before any class takes another.
Within a round, a fixed order spreads early turns across the choices of the first category, then across the next category inside each choice.
This lets a short run attempt different combinations before revisiting any class.
A turn that fails to build an input produces no output.
A class without an output gets up to three more turns before any class has a second output.
Inside a class, the choices that the class leaves open, such as those of a blocked category, take their values in order from one turn to the next.
Inside each class, adaptive random testing draws several candidates and keeps the one whose nearest earlier output is farthest away, using a distance $\delta$ between inputs.
With a single class, the same construction and adaptive random testing operate over the whole valid input domain. 

On PNG, the first five turns use the five color types without interlacing, and the next five use them with Adam7 (\cref{fig:pipeline}, panel~5).
If all 30 classes succeed on their first turn and the run lasts long enough, the first 30 outputs cover all 30 classes.
Even within one PNG class, fields such as width and height can vary from one turn to the next.

\subsection{Implementation}\label{subsec:implementation}

We implement the approach in our prototype \tablao, built on \fandango's engine. It runs inference once, before generating inputs.
It lifts constraints that list a field's literal values into its grammar rule, so that a rule with up to eight resulting literal alternatives can become a category.
First, for a repeated choice, it uses the alternative shared by all occurrences or a mixed-or-absent value. Second, for an optional part, it reads the first occurrence. Last, for bounded nesting, it uses the deepest level reached.
We set the default class budget to 32 as a practical cap on construction attempts per round, raising it when a single category needs more classes.

\tablao checks whether alternatives derive overlapping byte strings by parsing four samples of each under the others.
The check is exact for literal alternatives but can miss overlaps for other rules, since disjointness of context-free languages is undecidable~\cite{hopcroft1979introduction}.
The classes remain disjoint as derivation trees, but their byte strings may overlap.
Before generation, \tablao also tries to build an input in each class.
A successful trial confirms that the class is nonempty. If no trial succeeds, \tablao omits the class unless a trial leaves residual constraints that local search may still satisfy.
The implementation can therefore miss a feasible class.

For residual constraints, \tablao uses local search with the alternating variable method~\cite{korel1990automated}, which changes one field at a time while moving toward a satisfying value.
Adaptive random testing chooses among up to four valid candidates per turn by comparing their first 512 terminal values with the class's latest 32 outputs.
A class retires after two duplicate outputs and 32 consecutive duplicate candidate draws.
On PNG, the budget admits all 30 classes from the three header categories.
If bit depth were written as a constraint on one byte instead of five grammar alternatives, lifting would recover the same category.
\Cref{alg:generation} summarizes these choices.

\begin{algorithm}[t]
\caption{Input generation with \tablao.}
\label{alg:generation}
\setboolean{ALC@noend}{true}%
\begin{algorithmic}[1]
\REQUIRE specification $L$, a run budget
\STATE $K_1, \dots, K_N \leftarrow$ the classes of $L$, in turn order
\STATE $S \leftarrow \langle\,\rangle$
\WHILE{the run budget lasts and some class is active}
  \FOR{each active class $K_j$, in order}
    \IF{the run budget has ended}
      \STATE \textbf{break}
    \ENDIF
    \STATE set the open choices of $K_j$ for this turn
    \STATE $Q \leftarrow$ up to four candidate inputs built from $L_{K_j}$
    \STATE $M \leftarrow$ latest 32 outputs of $K_j$, or of $S$ if none
    \IF{$Q \ne \emptyset$}
      \IF{$M = \emptyset$}
        \STATE append any $d \in Q$ to $S$
      \ELSE
        \STATE append $\arg\max_{d \in Q} \min_{y \in M} \delta(d, y)$ to $S$
      \ENDIF
    \ENDIF
    \STATE retire $K_j$ after two duplicate outputs and 32 consecutive duplicate candidate draws
  \ENDFOR
\ENDWHILE
\RETURN $S$
\end{algorithmic}
\end{algorithm}

%% file: sections/evaluation.tex
\section{Evaluation}\label{sec:evaluation}
\newcommand{\tnsep}[1]{\num[group-separator={,},group-minimum-digits=4]{\tn{#1}}}

We evaluate \sbpt, as implemented in \tablao, on eight formats and ask four research questions:

\smallskip
\begin{rqlist}
\item\label{rq:origin} \textbf{What equivalence classes does \tablao infer, and how sensitive are they to the specification's wording?}
We compare the inferred classes with the classes an independent labeler reads from the input bytes, and test whether equivalent rewrites of a specification change the class count, the class boundaries, or how many classes are reached early.
\item\label{rq:spread} \textbf{How does \tablao compare with \fandango and \peach in equivalence-class and parser-code coverage?}
We compare class and parser-branch coverage within the same number of valid inputs, and class coverage within the same time. We then test whether classes reflect parser behavior: whether inputs from new or missed classes reach parser code that inputs from seen classes do not.
\item\label{rq:turns} \textbf{What do partitioning and turns each add to \tablao?}
We compare three configurations of the same construction (no partition, partition without turns, and the complete generator) in class coverage, parser coverage and valid-input yield, both early and over ten minutes, and measure what turns cost in throughput.
\item\label{rq:payoff} \textbf{Which bugs and vulnerabilities do these class gains expose, and why?}
We test the generated inputs differentially against format implementations and third-party readers, compare the confirmed bugs and vulnerabilities each generator exposes, trace those that only partitioning exposes to their classes, and measure how soon each generator exposes deviations between programs.
\end{rqlist}

\textit{Subjects and independent checks.}\label{subsec:setup}
We study PNG, BMP and TGA images, WAVE audio, TAR archives, and CBOR, JSON and XML documents.
For each format, we write a \fandango specification.
We count only inputs whose bytes pass an independent validity check: required format rules and full decoding where available (e.g., PNG chunk checksums and decoded pixels, TAR members read by \texttt{tarfile}).
An independent byte parser assigns each valid input an \emph{equivalence-class label} from its fields, such as PNG color type, bit depth and interlace method or the first TAR member's type. We chose fields that the format standards use to direct decoding, independently of the inference; PngSuite also groups PNG images by those header fields. Neither check uses the grammar or \tablao's inferred classes.
For code coverage, we instrument a production C parser per format: libspng, stb\_image (BMP and TGA), dr\_wav, libarchive, TinyCBOR, cJSON and Expat.
None of these measurements guides the generation.

\textit{Statistics.}
Per format, we compare \tablao with each other generator by the two-sided Mann-Whitney U test~\cite{mann1947} and the Vargha-Delaney \Ahat~\cite{vargha2000critique}, with Holm's correction over the formats~\cite{holm1979simple}.
\tablao wins on a format when the adjusted $p$ is below 0.05 and \Ahat exceeds 0.5, loses when $p$ is below 0.05 and \Ahat is below 0.5, and ties otherwise.
Pooled over formats and runs, we use sign tests and Mantel-Haenszel risk ratios~\cite{mantel1959statistical,greenland1985estimation} with 95\% bootstrap intervals over the runs.
We run the artifact's Linux Docker image on an Apple M2 Max with 64\,GB of memory, nine runs at a time.

%% file: sections/results.tex
\input{sections/results-rq12}
\input{sections/results-rq34}

%% file: sections/results-rq12.tex
\subsection{RQ1: What equivalence classes does \texorpdfstring{\tablao}{Tablao} infer, and how sensitive are they to the specification's wording?}\label{subsec:rq1}

\tablao infers a partition from every specification, with \tn{subjects/inferred/min} to \tn{subjects/inferred/max} classes per format (\cref{tab:subjects}), in a median of \tn{rq1/setup/inference_median/median}\,s.
On PNG, the \tn{subjects/png_large/inferred} inferred classes coincide with the \tn{subjects/png_large/declared} labeled ones. On BMP, one inferred class can contain both row orders, which the independent labeler counts separately; on TAR, the first member's type can cut across inferred classes. The counts need not match: inference can merge specification choices to meet its class budget, while the labeler can split or group inputs by other byte-level properties. Since the evaluation counts these independent labels, taking inferred classes in turns does not guarantee the observed class-coverage gain.

\textit{Agreement.}
We compare both partitions on the first 300 valid inputs of each run with the adjusted Rand index (ARI)~\cite{hubert1985comparing}, a chance-corrected score of the pairs of inputs that both partitions treat alike.
It is 1 for identical partitions and about 0 for unrelated ones.
The median ARI is \tn{x/agreement/png} on PNG, \tn{x/agreement/wave} to \tn{x/agreement/tga} on BMP, TGA and WAVE, and \tn{x/agreement/tar} to \tn{x/agreement/json} on TAR, CBOR, JSON and XML (\cref{tab:subjects}).
On PNG, BMP, TGA and WAVE, all inputs with the same label fall into one inferred class.
On the other four formats, the inference also separates choices that the labeler does not read, such as nested JSON types.

\begin{table}[t]
\rowcolors{2}{gray!15}{white}
\centering
\caption{Specification lines, labeled versus inferred classes, and the median adjusted Rand index (ARI) between both partitions.}
\label{tab:subjects}
\small
\begin{tabularx}{\columnwidth}{>{\raggedright\arraybackslash}X*{4}{>{\raggedleft\arraybackslash}X}}
\rowcolor{tableheader}
\textbf{Format} & \textbf{Lines} & \textbf{Labeled} & \textbf{Inferred} & \textbf{ARI}\\
\hline
PNG & \tn{subjects/png_large/lines} & \tn{subjects/png_large/declared} & \tn{subjects/png_large/inferred} & \tn{x/agreement/png}\\
BMP & \tn{subjects/bmp_large/lines} & \tn{subjects/bmp_large/declared} & \tn{subjects/bmp_large/inferred} & \tn{x/agreement/bmp}\\
TGA & \tn{subjects/tga_large/lines} & \tn{subjects/tga_large/declared} & \tn{subjects/tga_large/inferred} & \tn{x/agreement/tga}\\
WAVE & \tn{subjects/wave_large/lines} & \tn{subjects/wave_large/declared} & \tn{subjects/wave_large/inferred} & \tn{x/agreement/wave}\\
TAR & \tn{subjects/tar_large/lines} & \tn{subjects/tar_large/declared} & \tn{subjects/tar_large/inferred} & \tn{x/agreement/tar}\\
CBOR & \tn{subjects/cbor_large/lines} & \tn{subjects/cbor_large/declared} & \tn{subjects/cbor_large/inferred} & \tn{x/agreement/cbor}\\
JSON & \tn{subjects/json_large/lines} & \tn{subjects/json_large/declared} & \tn{subjects/json_large/inferred} & \tn{x/agreement/json}\\
XML & \tn{subjects/xml_large/lines} & \tn{subjects/xml_large/declared} & \tn{subjects/xml_large/inferred} & \tn{x/agreement/xml}\\
\hline
\textbf{Total} & \tnsep{subjects/lines/total} & \tn{subjects/declared/total} & \tn{subjects/inferred/total} & \\
\end{tabularx}
\end{table}

\textit{Rewriting.}
To test whether wording changes the partition, we make five equivalent rewrites of each specification: reorder alternatives, replace a choice with a membership or a disjunction constraint, inline rules, and combine the changes.
All \tn{rq1/invariance/ari/count} rewrites that change the text infer the same number of classes as the original; \tn{rq1/invariance/identical} preserve the partition exactly. The others change some class boundaries, with a minimum ARI of \tn{rq1/invariance/ari/min} to the original partition. Across \tn{x/rewrites/runs} runs per rewrite, the median number of labeled classes reached at the same input budget differs by at most \tn{x/rewrites/change} within any format.

\highlight{\tablao infers \tn{subjects/inferred/min} to \tn{subjects/inferred/max} equivalence classes from each of the eight specifications. Equivalent rewrites move some class boundaries but change median class coverage by at most \tn{x/rewrites/change} classes on any format.}

\subsection{RQ2: How does \texorpdfstring{\tablao}{Tablao} compare with \texorpdfstring{\fandango}{Fandango} and \texorpdfstring{\peach}{Peach} in equivalence-class and parser-code coverage?}\label{subsec:rq2}

\textit{Setup.}
We compare \tablao with \fandango 1.3.2 (default settings)~\cite{amaya2025fandango} and \peach Community 3.1.124~\cite{peach2021docs}.
\tablao and \fandango use the same grammar and constraints; \peach uses pits ported from those specifications, with fixups for lengths and checksums and a valid default built from their first legal alternatives; we provide no sample files.
Its \texttt{Free} test uses \peach's default mutation strategy except for three mutators that can remove, duplicate, or swap fixed elements.
Let $k$ be the number of labeled classes seen in any run.
The XML labeler defines \tn{subjects/xml_large/declared} classes, but only \tn{subjects/xml_large/k} appeared in our runs. XML therefore has $k=\tn{subjects/xml_large/k}$.
We compare each generator's first $k$ valid inputs, or all its valid inputs if it produces fewer.
At this budget, we count each emitted valid input once, although \tablao chooses it from up to four candidates.
The separate equal-time comparison with \fandango accounts for this generation cost.
We use 30 independent runs per generator and format. A three-run pilot sets the format-specific time budget $T$ for the shared-engine runs; \peach runs for ten minutes.\footnote{The pilot sets $T$ to the slowest median time to produce 300 valid inputs among shared-engine configurations that reach 300. A run continues until it has both 300 valid inputs and elapsed time $T$, unless it hits the 5\,GB limit or the safety cutoff $\min(600\,\mathrm{s},\max(120\,\mathrm{s},2T))$. The same runs continue to ten minutes to measure later class discovery and parser coverage.}

\textit{Coverage.}
Within $k$ valid inputs, \tablao reaches \tn{rq3/classes@k/tablao/share_pct}\% of the classes observed across formats, against \tn{rq3/classes@k/fandango/share_pct}\% for \fandango and \tn{x/peach/classes}\% for \peach (\cref{tab:parser-code}).
\tablao also covers more parser branches than both baselines on every format. Within the first 120 valid inputs, it also covers more distinct grammar paths of up to three nonterminals~\cite{havrikov2019systematically} than \fandango on all eight formats. The gain is \tn{x/grammar/least}\% to \tn{x/grammar/most}\% on the \tn{x/grammar/formats/word} formats where \fandango's median run produces valid inputs. At the shared-engine time budget $T$, \tablao reaches \tn{rq3/classes@T/tablao/share_pct}\% of classes against \tn{rq3/classes@T/fandango/share_pct}\% for \fandango.
\begin{table}[t]
\centering
\rowcolors{2}{gray!15}{white}
\caption{Distinct equivalence classes and covered parser branches in the first $k$ valid inputs (per-format medians over runs). Totals sum those medians.}
\label{tab:parser-code}
\small
\setlength{\tabcolsep}{2pt}\setlength{\aboverulesep}{1pt}\setlength{\belowrulesep}{1pt}
\newcommand{\sumformatmedians}[2]{\num[group-separator={,},group-minimum-digits=4]{\fpeval{%
  \tn{#1/png_large/#2}+\tn{#1/bmp_large/#2}+\tn{#1/tga_large/#2}+\tn{#1/wave_large/#2}+%
  \tn{#1/tar_large/#2}+\tn{#1/cbor_large/#2}+\tn{#1/json_large/#2}+\tn{#1/xml_large/#2}}}}
\begin{tabularx}{\columnwidth}{>{\raggedright\arraybackslash}Xrrrrrr}
\rowcolor{tableheader}
\textbf{Format ($k$)} & \multicolumn{2}{c}{\tablao} & \multicolumn{2}{c}{\fandango} & \multicolumn{2}{c}{\peach}\\
\rowcolor{tableheader}
 & Classes & Branches & Classes & Branches & Classes & Branches\\
\hline
PNG (\tn{subjects/png_large/k}) & \tn{rq3/classes@k/png_large/tablao} & \tnsep{rq4/coverage/branches@k/fandango/png_large/tablao_median} & \tn{rq3/classes@k/png_large/fandango} & \tnsep{rq4/coverage/branches@k/fandango/png_large/other_median} & \tn{rq2/peach/free/classes@k/png_large/median} & \tnsep{rq2/peach/free/branches@k/png_large/median}\\
BMP (\tn{subjects/bmp_large/k}) & \tn{rq3/classes@k/bmp_large/tablao} & \tnsep{rq4/coverage/branches@k/fandango/bmp_large/tablao_median} & \tn{rq3/classes@k/bmp_large/fandango} & \tnsep{rq4/coverage/branches@k/fandango/bmp_large/other_median} & \tn{rq2/peach/free/classes@k/bmp_large/median} & \tnsep{rq2/peach/free/branches@k/bmp_large/median}\\
TGA (\tn{subjects/tga_large/k}) & \tn{rq3/classes@k/tga_large/tablao} & \tnsep{rq4/coverage/branches@k/fandango/tga_large/tablao_median} & \tn{rq3/classes@k/tga_large/fandango} & \tnsep{rq4/coverage/branches@k/fandango/tga_large/other_median} & \tn{rq2/peach/free/classes@k/tga_large/median} & \tnsep{rq2/peach/free/branches@k/tga_large/median}\\
WAVE (\tn{subjects/wave_large/k}) & \tn{rq3/classes@k/wave_large/tablao} & \tnsep{rq4/coverage/branches@k/fandango/wave_large/tablao_median} & \tn{rq3/classes@k/wave_large/fandango} & \tnsep{rq4/coverage/branches@k/fandango/wave_large/other_median} & \tn{rq2/peach/free/classes@k/wave_large/median} & \tnsep{rq2/peach/free/branches@k/wave_large/median}\\
TAR (\tn{subjects/tar_large/k}) & \tn{rq3/classes@k/tar_large/tablao} & \tnsep{rq4/coverage/branches@k/fandango/tar_large/tablao_median} & \tn{rq3/classes@k/tar_large/fandango} & \tnsep{rq4/coverage/branches@k/fandango/tar_large/other_median} & \tn{rq2/peach/free/classes@k/tar_large/median} & \tnsep{rq2/peach/free/branches@k/tar_large/median}\\
CBOR (\tn{subjects/cbor_large/k}) & \tn{rq3/classes@k/cbor_large/tablao} & \tnsep{rq4/coverage/branches@k/fandango/cbor_large/tablao_median} & \tn{rq3/classes@k/cbor_large/fandango} & \tnsep{rq4/coverage/branches@k/fandango/cbor_large/other_median} & \tn{rq2/peach/free/classes@k/cbor_large/median} & \tnsep{rq2/peach/free/branches@k/cbor_large/median}\\
JSON (\tn{subjects/json_large/k}) & \tn{rq3/classes@k/json_large/tablao} & \tnsep{rq4/coverage/branches@k/fandango/json_large/tablao_median} & \tn{rq3/classes@k/json_large/fandango} & \tnsep{rq4/coverage/branches@k/fandango/json_large/other_median} & \tn{rq2/peach/free/classes@k/json_large/median} & \tnsep{rq2/peach/free/branches@k/json_large/median}\\
XML (\tn{subjects/xml_large/k}) & \tn{rq3/classes@k/xml_large/tablao} & \tnsep{rq4/coverage/branches@k/fandango/xml_large/tablao_median} & \tn{rq3/classes@k/xml_large/fandango} & \tnsep{rq4/coverage/branches@k/fandango/xml_large/other_median} & \tn{rq2/peach/free/classes@k/xml_large/median} & \tnsep{rq2/peach/free/branches@k/xml_large/median}\\
\hline
\textbf{Total} & \sumformatmedians{rq3/classes@k}{tablao} & \sumformatmedians{rq4/coverage/branches@k/fandango}{tablao_median} & \sumformatmedians{rq3/classes@k}{fandango} & \sumformatmedians{rq4/coverage/branches@k/fandango}{other_median} & \sumformatmedians{rq2/peach/free/classes@k}{median} & \sumformatmedians{rq2/peach/free/branches@k}{median}\\
\end{tabularx}
\end{table}

\begin{figure*}[t]
\centering
\includegraphics[width=\textwidth]{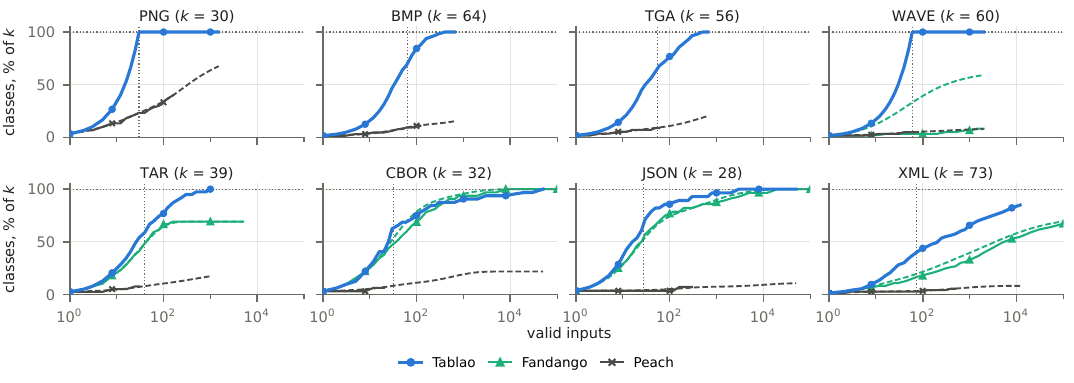}
\caption{Class reach in ten-minute runs. Dotted lines mark $k$; dashed lines predict independent draws at each baseline's observed class frequencies~\cite{bohme2018stads}. Curves end at the last valid input.}
\label{fig:discovery}
\end{figure*}

\textit{Why the baselines miss classes.}
\fandango can generate many valid inputs without reaching many classes: after ten minutes and \tnsep{rq2/tar_large/fandango/valid_600} valid TAR inputs, it still misses \tn{rq2/tar_large/fandango/missed_600} of \tn{subjects/tar_large/k} classes. Its median ten-minute run produces no valid PNG, BMP or TGA input.
On these formats, \peach is the stronger baseline (\cref{tab:parser-code}), and \tablao's branch leads and the \tn{x/bugs/tablao/unique/word} defects that only partitioning exposes hold against it as well.
\peach's mutations cluster around its default input: a median of \tn{rq2/peach/free/top_share_pct/median}\% of its valid inputs per format belong to one class, and all its valid WAVE inputs use PCM.
The discovery curves (\cref{fig:discovery}) show both effects. On WAVE, \fandango reaches \tn{x/wave/observed}\% of $k$ after \tnsep{rq2/wave_large/fandango/valid_600} valid inputs, below the \tn{x/wave/predicted}\% predicted by independent draws at pooled class frequencies; its search appears to stay within one region during a run.
CBOR is the sole format where \fandango reaches every class sooner than \tablao in the ten-minute runs.

\begin{figure}[t]
\centering
\includegraphics[width=\columnwidth]{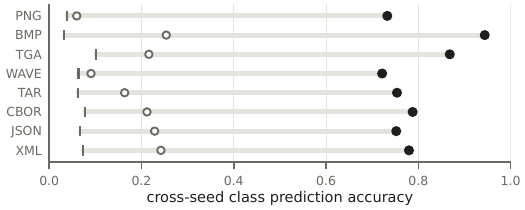}
\caption{Parser code distinguishes independently labeled classes. Filled circles predict an input's class from the nearest branch-side set in another run; hollow circles match by input size, and ticks show the best of 100 class-label permutations. The check uses up to 120 inputs per run.}
\label{fig:class-code}
\end{figure}

\textit{Class reach and parser code.}
A labeled class also corresponds to parser behavior: the closest input from another run by covered branch outcomes predicts its class with a median accuracy of \tn{x/prediction/accuracy}\% across formats, against \tn{x/prediction/size}\% when matching by input size and at most \tn{x/prediction/null}\% after permuting class labels (\cref{fig:class-code}).
A \emph{side bucket} combines a branch outcome with an AFL hit-count range~\cite{zalewski2016afl}.
Pooling \fandango and the two RQ3 ablations, first inputs from new equivalence classes reach new side buckets \tn{rq4/novelty/buckets/mh/rr} times as often as seen-class inputs at similar positions within each run.
To test missed classes, we compare one input per missing class with an equal number from seen classes; both sets come from other \fandango runs for \fandango, or from all generators' other runs for \peach.
The missing-class inputs recover \tn{rq4/attribution/fandango/recovered_missing_pct}\% of \fandango's absent parser branches, against \tn{rq4/attribution/fandango/recovered_seen_pct}\% from seen classes; for \peach, the figures are \tn{rq2/peach/free/code/peach/recovered_missing_pct}\% and \tn{rq2/peach/free/code/peach/recovered_seen_pct}\%.
These results support equivalence-class coverage as a black-box guide to new parser code.

\highlight{With budgets of \tn{subjects/k/min} to \tn{subjects/k/max} valid inputs per format, \tablao leads both baselines in equivalence-class and parser-code coverage on all eight formats. The classes that the baselines miss contain parser branches that they miss too.}

%% file: sections/results-rq34.tex
\subsection{RQ3: What do partitioning and turns each add to \texorpdfstring{\tablao}{Tablao}?}\label{subsec:rq3}

\textit{Setup.}
Our three configurations share specifications, engine and construction: \nopart{} generates over the whole domain, \noturns{} adds inferred classes but draws each input's class at the natural odds of \fandango's grammar fuzzer, and \tablao{} takes the classes in turns.
The first two isolate partitioning; the last two isolate turns.

\begin{table}[t]
\centering
\rowcolors{2}{gray!15}{white}
\caption{Labeled equivalence classes reached by $k$ valid inputs (medians over 30 runs). Bottom rows give the share of all observed classes reached by $k$ inputs and by time $T$.}
\label{tab:ablation}
\small
\setlength{\tabcolsep}{3pt}\setlength{\aboverulesep}{1pt}\setlength{\belowrulesep}{1pt}
\begin{tabularx}{\columnwidth}{lrr>{\raggedleft\arraybackslash}X}
\rowcolor{tableheader} \textbf{Format} & \nopart & \noturns & \tablao\\
\hline
PNG & \tn{rq3/classes@k/png_large/tablao-nopartition} & \tn{rq3/classes@k/png_large/tablao-noturns} & \tn{rq3/classes@k/png_large/tablao}\\
BMP & \tn{rq3/classes@k/bmp_large/tablao-nopartition} & \tn{rq3/classes@k/bmp_large/tablao-noturns} & \tn{rq3/classes@k/bmp_large/tablao}\\
TGA & \tn{rq3/classes@k/tga_large/tablao-nopartition} & \tn{rq3/classes@k/tga_large/tablao-noturns} & \tn{rq3/classes@k/tga_large/tablao}\\
\addlinespace[2pt]
WAVE & \tn{rq3/classes@k/wave_large/tablao-nopartition} & \tn{rq3/classes@k/wave_large/tablao-noturns} & \tn{rq3/classes@k/wave_large/tablao}\\
TAR & \tn{rq3/classes@k/tar_large/tablao-nopartition} & \tn{rq3/classes@k/tar_large/tablao-noturns} & \tn{rq3/classes@k/tar_large/tablao}\\
\addlinespace[2pt]
CBOR & \tn{rq3/classes@k/cbor_large/tablao-nopartition} & \tn{rq3/classes@k/cbor_large/tablao-noturns} & \tn{rq3/classes@k/cbor_large/tablao}\\
JSON & \tn{rq3/classes@k/json_large/tablao-nopartition} & \tn{rq3/classes@k/json_large/tablao-noturns} & \tn{rq3/classes@k/json_large/tablao}\\
XML & \tn{rq3/classes@k/xml_large/tablao-nopartition} & \tn{rq3/classes@k/xml_large/tablao-noturns} & \tn{rq3/classes@k/xml_large/tablao}\\
\hline
\textbf{At $k$} & \tn{rq3/classes@k/tablao-nopartition/share_pct}\% & \tn{rq3/classes@k/tablao-noturns/share_pct}\% & \tn{rq3/classes@k/tablao/share_pct}\%\\
\textbf{At $T$} & \tn{rq3/classes@T/tablao-nopartition/share_pct}\% & \tn{rq3/classes@T/tablao-noturns/share_pct}\% & \tn{rq3/classes@T/tablao/share_pct}\%\\
\end{tabularx}
\end{table}

\textit{Partition.}
Adding the partition (\noturns{} versus \nopart) raises overall labeled-class reach from \tn{rq3/classes@k/tablao-nopartition/share_pct}\% to \tn{rq3/classes@k/tablao-noturns/share_pct}\% within $k$ inputs, and from \tn{rq3/classes@T/tablao-nopartition/share_pct}\% to \tn{rq3/classes@T/tablao-noturns/share_pct}\% by time $T$ (\cref{tab:ablation}).
These missed classes matter for code: on productive \nopart runs, one input per missed class recovers \tn{rq4/attribution/tablao-nopartition/recovered_missing_pct}\% of absent parser branches, against \tn{rq4/attribution/tablao-nopartition/recovered_seen_pct}\% from as many inputs in already reached classes.
The partition also increases parser-branch coverage on five formats.
On CBOR, JSON and XML, however, \noturns{} reaches fewer classes than \nopart (\cref{tab:ablation}): on these recursive formats, the grammar fuzzer's odds concentrate on a few classes, while \nopart's adaptive random testing spreads its inputs across the whole domain. Turns remove this skew.
On constrained formats, the partition makes valid inputs easier to build: in ten minutes, \noturns{} produces \tnsep{rq2/png_large/tablao-noturns/valid_600} PNG and \tn{rq2/bmp_large/tablao-noturns/valid_600} BMP images, versus \tn{rq2/png_large/tablao-nopartition/valid_600} and \tn{rq2/bmp_large/tablao-nopartition/valid_600} for \nopart. Fixing class choices turns conditional constraints, such as the palette size of indexed PNG images, into fields that are computed directly; unconditional ones, such as checksums, are computed in \nopart too.

\begin{figure*}[t]
\centering
\includegraphics[width=\textwidth]{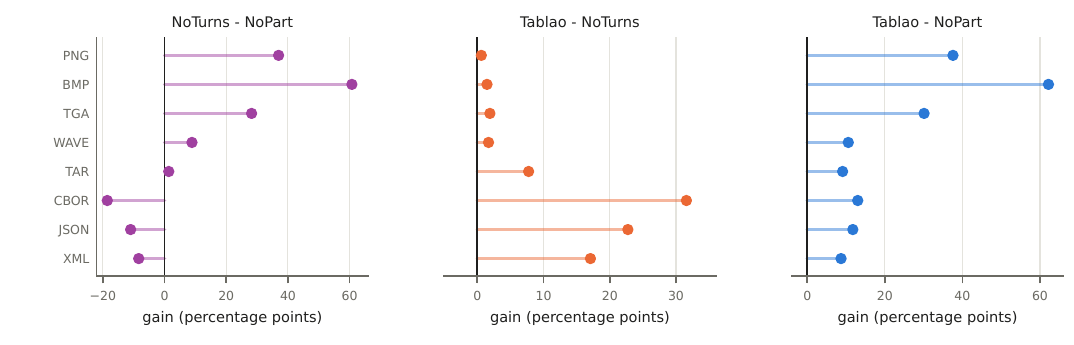}
\caption{Early parser-code gains from partitioning (\noturns{} versus \nopart), turns (\tablao{} versus \noturns), and both together (\tablao{} versus \nopart). Each marker is the difference, in percentage points, between the configurations' median shares of all side buckets observed for the format after 30 valid inputs (30 runs each). \nopart produces no valid BMP input.}
\label{fig:ablation-code}
\end{figure*}

\textit{Turns.}
Taking classes in turns (\tablao{} versus \noturns) raises first-$k$ labeled-class coverage from \tn{rq3/classes@k/tablao-noturns/share_pct}\% to \tn{rq3/classes@k/tablao/share_pct}\% (\cref{tab:ablation}).
On WAVE, \tablao reaches all \tn{subjects/wave_large/k} labeled classes within $k$ inputs, while \noturns reaches \tn{rq3/classes@k/wave_large/tablao-noturns}; its \tn{subjects/wave_large/inferred} inferred classes reach them because each class cycles through its open choices (\cref{subsec:turns}).
Natural-odds sampling leaves many CBOR, JSON and XML classes unseen; turns distribute early inputs among them. After 30 inputs, \tablao has the highest median side-bucket coverage of the three variants on all eight formats (\cref{fig:ablation-code}). At $k$ inputs, it covers more parser branches than \noturns{} on \tn{x/turns/branches/wins} formats and ties on \tn{x/turns/branches/ties}; its median side-bucket lead is \tn{rq4/gap/buckets/bytes/tablao-noturns/k/median_pts} percentage points when matching generated bytes.
Turns cost raw input throughput on fast formats: producing 300 valid JSON inputs takes a median of \tn{x/json300/tablao}\,s with \tablao{} and \tn{x/json300/noturns}\,s with \noturns.
Even at the same generation-time budget $T$, \tablao reaches \tn{rq3/classes@T/tablao/share_pct}\% of observed classes against \tn{rq3/classes@T/tablao-noturns/share_pct}\% for \noturns. The larger first-$k$ gap shows that turns chiefly bring diverse classes forward.

\textit{Class budget.}
At the early $k$-input budget, the default 32-class cap outperforms 16 on \tn{rq3/ablation/tablao-budget16/wins} formats and 64 on \tn{rq3/ablation/tablao-budget64/wins}, with ties otherwise (Holm-adjusted tests).

\textit{Adaptive random testing.}
We replace adaptive random testing with a simpler choice, the first candidate that uses a new grammar rule or path.
This variant ties with \tablao on all eight formats, in labeled classes at $k$ inputs and in parser branches at 300.
The gains above therefore come from the partition and the turns, not from the choice among candidates.

\textit{Ten-minute budget.}
Across 30 ten-minute runs per format, the per-format median labeled classes sum to \tn{x/long/classes/tablao} of \tn{subjects/k/total} for \tablao, \tn{x/long/classes/noturns} for \noturns and \tn{x/long/classes/nopart} for \nopart. At the end of those runs, \tablao still covers \tn{x/long/branches/png} more PNG, \tn{x/long/branches/bmp} more BMP and \tn{x/long/branches/tga} more TGA parser branches than \nopart. It covers \tn{x/long/branches/xml/word} fewer on XML and ties on the other four formats. The TGA lead persists despite \nopart producing a median of \tnsep{rq2/tga_large/tablao-nopartition/valid_600} valid inputs. \noturns catches up in distinct branches, while reaching \tn{x/long/classes/gap} fewer classes than \tablao.

\highlight{Within $k$ valid inputs, partitioning raises class coverage from \tn{rq3/classes@k/tablao-nopartition/share_pct}\% to \tn{rq3/classes@k/tablao-noturns/share_pct}\%, and turns raise it to \tn{rq3/classes@k/tablao/share_pct}\%. After ten minutes, the partition still brings more parser branches on PNG, BMP and TGA.}

\subsection{RQ4: Which bugs and vulnerabilities do these class gains expose, and why?}\label{subsec:rq4}

\textit{Setup.}
We apply differential testing~\cite{mckeeman1998differential,petsios2017nezha}.
From each of 30 independent runs per generator and format, we take up to the first 300 valid inputs.
We test them with \tn{subjects/implementations/min} to \tn{subjects/implementations/max} independent format implementations per format, including libpng, libxml2, Expat, libarchive, FFmpeg, ImageMagick and OpenCV, and with \tn{rq4/readers/ran} third-party readers from PyPI, npm, crates.io, Go and command-line tools.
A \emph{deviation} is one program's rejection, crash, hang, different value or wrong detected type relative to the majority on the same input~\cite{yang2011finding}.
We count each bug once when a reader violates the standard or its documentation; a bug with a security impact counts as a vulnerability.

Across all five generators, triage of reader deviations finds \tn{x/bugs/bugs} bugs and \tn{x/bugs/vulns} vulnerabilities, including bugs in OpenCV, FFmpeg, Go's XML library and lxml.
\tablao exposes all of them, and \noturns exposes \tn{x/bugs/noturns/bugs} bugs and all \tn{x/bugs/noturns/vulns} vulnerabilities (\cref{tab:reader-defects}).

\textit{Partition.}
Of the \tn{x/bugs/nopart/missed} defects \nopart misses, \fandango exposes \tn{x/bugs/nopart/missed/fandango/word}. The partitioned configurations expose the remaining \tn{x/bugs/partition/defects}, \tn{x/bugs/partition/bugs/word} bugs and \tn{x/bugs/partition/vulns/word} denial-of-service vulnerability. \peach independently exposes \tn{x/bugs/partition/peach/word} of those bugs, leaving \tn{x/bugs/partition/exclusive/word} bugs and \tn{x/bugs/partition/vulns/word} vulnerability exclusive to the partitioned configurations across all five generators.

\begin{table}[t]
\centering
\rowcolors{2}{gray!15}{white}
\caption{The \tn{x/bugs/bugs} bugs and \tn{x/bugs/vulns} vulnerabilities. Unique and missed count both defect types. Unique defects are exposed by no other row; for \tablao and \noturns, by none of the three rows below them.}
\label{tab:reader-defects}
\small
\setlength{\aboverulesep}{1pt}\setlength{\belowrulesep}{1pt}
\setlength{\tabcolsep}{3pt}
\begin{tabularx}{\columnwidth}{>{\raggedright\arraybackslash}Xrrrr}
\rowcolor{tableheader}
\textbf{Generator} & \textbf{Bugs} & \textbf{Vulnerabilities} & \textbf{Unique} & \textbf{Missed}\\
\hline
\tablao & \textbf{\tn{x/bugs/tablao/bugs}} & \textbf{\tn{x/bugs/tablao/vulns}} & \textbf{\tn{x/bugs/tablao/unique}} & \textbf{\tn{x/bugs/tablao/missed}}\\
\noturns & \tn{x/bugs/noturns/bugs} & \textbf{\tn{x/bugs/noturns/vulns}} & \tn{x/bugs/noturns/unique} & \tn{x/bugs/noturns/missed}\\
\nopart & \tn{x/bugs/nopart/bugs} & \tn{x/bugs/nopart/vulns} & \tn{x/bugs/nopart/unique} & \tn{x/bugs/nopart/missed}\\
\fandango & \tn{x/bugs/fandango/bugs} & \tn{x/bugs/fandango/vulns} & \tn{x/bugs/fandango/unique} & \tn{x/bugs/fandango/missed}\\
\peach & \tn{x/bugs/peach/bugs} & \tn{x/bugs/peach/vulns} & \tn{x/bugs/peach/unique} & \tn{x/bugs/peach/missed}\\
\end{tabularx}
\end{table}

Of the \tn{x/bugs/partition/defects} defects, one concerns TGA images with 16-bit color-map entries.
These images span eight labeled classes that neither \fandango nor \nopart reaches in any run, even though \nopart builds a median of \tnsep{rq2/tga_large/tablao-nopartition/valid_600} valid TGA images in ten minutes. \peach also reaches 16-bit color-map inputs.
\tn{x/bugs/bmp/Word} more occur on BMP, where fixing a class also makes the constraints easier to solve: in ten minutes \nopart builds no valid BMP input.
The \tn{x/bugs/bmp/word} on BMP involve header versions, compressions, color tables and row orders, such as 16-bit bit fields under a 108- or 124-byte header. The remaining two, on TAR and XML, are file-type misclassifications.
On PNG, \nopart builds a median of \tn{x/nopart/png600} valid inputs in ten minutes. An image so narrow that an Adam7 interlace pass has no columns makes a reader throw from its decompression callback; such images expose this defect in all 30 runs with the partition and in \tn{x/bugs/adam7/nopart/word} without it.

\textit{Turns.}
Taking classes in turns exposes deviations sooner.
Within the first 30 inputs, \tablao exposes the most deviations in format implementations and readers.
Against \noturns, \nopart and \fandango, respectively, it wins on \tn{rq4/implementations/deviations@30/tablao-noturns/wins}, \tn{rq4/implementations/deviations@30/tablao-nopartition/wins} and \tn{rq4/implementations/deviations@30/fandango/wins} formats in the implementations and on \tn{rq4/readers/deviations@30/tablao-noturns/wins}, \tn{rq4/readers/deviations@30/tablao-nopartition/wins} and \tn{rq4/readers/deviations@30/fandango/wins} formats in the readers, with no losses.
Pooled across formats and runs, it exposes more implementation deviations than \noturns in \tn{rq4/implementations/deviations@30/tablao-noturns/pooled/wins} runs and fewer in \tn{rq4/implementations/deviations@30/tablao-noturns/pooled/losses}; for reader deviations the counts are \tn{rq4/readers/deviations@30/tablao-noturns/pooled/wins} and \tn{rq4/readers/deviations@30/tablao-noturns/pooled/losses} (sign tests, \pv{rq4/readers/deviations@30/tablao-noturns/pooled/p}).
Against \peach, \tablao has a higher median reader-deviation count on every format within the first 30 valid inputs.
Among \fandango, \nopart and \noturns, first inputs from new equivalence classes expose a new implementation deviation \tn{rq4/implementations/novelty/mh/rr} times as often as seen-class inputs at similar positions within each run (95\% interval \tn{rq4/implementations/novelty/mh/rr/low} to \tn{rq4/implementations/novelty/mh/rr/high}); for reader deviations, the ratio is \tn{rq4/readers/novelty/mh/rr}.
The overall lead remains at input 300.
It also holds against \peach in median implementation deviations on every format.

\textit{Missed cases.}
The \tn{x/bugs/noturns/missed/word} bugs that \tablao exposes and \noturns misses are file-type misclassifications, each exposed in at most \tn{x/bugs/chance/word} of \tablao's 30 runs.
All of them require leading TAR or XML bytes not targeted by our current implementation.
More sampling within classes could expose them with \noturns.
We reported \tn{x/bugs/reported} of the \tn{x/bugs/total} findings to the maintainers. Another \tn{x/bugs/foreknown} were already known. The remaining \tn{x/bugs/archived/word} are in archived repositories. By 29 December 2026, the maintainers had fixed \tn{x/bugs/fixed} of the reported findings, including \tn{x/bugs/fixed/vulns/word} vulnerabilities, and declined \tn{x/bugs/declined/word}.

\highlight{\tablao exposes all \tn{x/bugs/bugs} bugs and \tn{x/bugs/vulns} vulnerabilities. Only partitioned generation exposes \tn{x/bugs/partition/exclusive/word} of these bugs and \tn{x/bugs/partition/vulns/word} of these vulnerabilities. Turns expose deviations earlier.}

%% file: sections/threats.tex
\subsection{Threats to Validity}\label{sec:threats}

\textit{Construct validity.}
Equivalence-class coverage depends on how the input classes are defined.
Our labelers read classes from input bytes, share no code with the specifications, and are hidden from \tablao; RQ2 checks whether missed classes reach different parser code.

\textit{Internal validity.}
We wrote the specifications ourselves, and an error in them or another wording could change the results.
The independent validity checks accept all \tn{x/checked/millions}~million inputs that \tablao generates in its ten-minute runs.
RQ1 checks five equivalent rewrites per specification. Class counts stay the same, although some class boundaries change.
The four primary generators share those specifications and independent validity oracles and our evaluation isolates each mechanism.
We checked that \peach's pits can express every class they miss, though their defaults may bias sampling.
We compare equal valid inputs and equal generation time.
Partition inference takes a median of \tn{rq1/setup/inference_median/median}\,s across formats and runs once per specification; equal-time comparisons exclude this setup.

\textit{External validity.}
Our eight formats span different kinds of data, but each specification covers only part of its format, and results may differ on other formats.
Chance can make small effects look larger.
We use 30 runs per generator and format, correct per-format tests for multiple comparisons, and check pooled claims with sign tests and bootstrap intervals.

%% file: sections/limitations.tex
\section{Limitations}\label{sec:limitations}

\textit{Specification granularity.}
\Sbpt can only partition the variability that a specification states.
A choice tested inside a function that a constraint calls, or written with alternatives that can derive the same string, such as the palette of PNG, yields no category.
Mining grammars from parser code~\cite{bettscheider2025inferring} or synthesizing specifications from standards and an implementation~\cite{liu2025synthesizing} may add such choices.

\textit{Even turns.}
Equal turns can help when failures lie in classes a generator rarely samples, but offer no general guarantee~\cite{hamlet1990partition,weyuker1991analyzing}.
They hedge against uncertain class failure rates~\cite{gutjahr1999partition}; proportional sampling assumes known class sizes~\cite{chen1994relationship} and may still delay rare classes.
Swarm testing likewise shows that diversity can improve coverage and fault detection~\cite{groce2012swarm}.

\textit{Class budget.}
When the categories exceed the class budget, later ones are combined pairwise. A combination of three of their choices then comes by chance (\cref{subsec:classes}).

\textit{Nested structures.}
At 300 valid inputs, the three \tablao configurations have the same median parser-branch count: \tn{x/nested/cbor} on CBOR and \tn{x/nested/json} on JSON.
Turns reach more labeled classes by $k$ inputs, but not a higher branch count by 300 inputs in these parsers.
Parsers that exercise more paths through nested structures might show a larger branch-coverage gain.

\textit{Valid inputs only.}
\Sbpt partitions the valid input domain, while many parser bugs lie in how a program rejects invalid inputs.
These remain the task of fuzzers, or of inputs just outside a class (\cref{sec:conclusion}).

%% file: sections/related.tex
\section{Related Work}\label{sec:related}

\textit{Valid-input generation.}
Grammar-based generators produce well-formed inputs~\cite{hanford1970automatic,purdom1972sentence,godefroid2008grammar}; \isla~\cite{steinhofel2023input} and \fandango~\cite{amaya2025fandango} also enforce semantic constraints (\cref{subsec:solving}).
\fandango's compiled successor improves generation speed and constraint search~\cite{crump2026highperformance}, and class selection could be added to either engine.
The $k$-path generator systematically covers grammar elements and local derivation paths~\cite{havrikov2019systematically}, whereas \sbpt targets feasible combinations of choices under the specification's constraints.

\textit{Controlling diversity.}
Zest uses coverage and validity feedback~\cite{padhye2019zest}, while learned or optimized grammar weights change the odds of alternatives~\cite{soremekun2020inputs,poulding2015stochastic} and QuickCheck lets testers label generated inputs and weight generator alternatives~\cite{claessen2000quickcheck}.
These methods can favor rare choices, but still sample their combinations by chance.
Feature-focused test generation extracts features from a \fandango specification and pins one value in each overlapping slice~\cite{amaya2026feature}; our classes are disjoint.

\textit{Partition testing.}
Category-partition and classification trees ask testers to define categories~\cite{ostrand1988category,grochtmann1993classification}.
XPT automatically derives test subdomains from XML Schema and generates conforming XML instances~\cite{bertolino2007xpt}.
L\"ammel and Schulte control combinatorial coverage of grammar derivations~\cite{laemmel2006controllable}; Salecker and Glesner select tests for combinations of grammar rules~\cite{salecker2012combinatorial}; YouGen supports covering-array tags~\cite{hoffman2011yougen}; and QuickCover uses combinatorial descriptions to improve random testing of structured values~\cite{goldstein2021cover}.
\tablao infers classes from grammar alternatives and semantic constraints, prunes infeasible combinations, constructs inputs within each class, and takes the classes in turns.
Stocks and Carrington derive classes from formal models of operations~\cite{stocks1996framework}.
Combinatorial testing covers combinations of a few choices~\cite{cohen1997aetg,lei1998ipo,nie2011survey}, while \sbpt keeps full combinations within its class budget and tries to cover pairs beyond it (\cref{subsec:classes}).

\textit{Structure-aware fuzzing and search.}
FormatFuzzer generates binary inputs from 010~Editor templates~\cite{dutra2024formatfuzzer} and \peach uses relations and fixups to compute fields~\cite{peach2021docs}.
FormatFuzzer ships generators for PNG, BMP and WAV, but targets binary file formats and cannot serve as a baseline across all eight formats.
Novelty and Quality-Diversity search select candidates by behavior~\cite{lehman2011abandoning,mouret2015illuminating}, whereas \sbpt sets its diversity target from the specification and uses adaptive random testing only inside classes~\cite{ciupa2008artoo,huang2021survey}.

%% file: sections/conclusion.tex
\section{Conclusion and Future Work}\label{sec:conclusion}

Valid inputs can still exercise only a narrow part of a format.
We introduced \emph{\sbpt} to infer equivalence classes from a specification, construct valid inputs inside each class, and take the classes in turns.

Among its first $k$ valid inputs, \tablao reaches \tn{rq3/classes@k/tablao/share_pct}\% of the classes observed across all runs, against \tn{rq3/classes@k/fandango/share_pct}\% for \fandango.
New equivalence classes are more likely to reach parser code missed by earlier inputs, making their coverage a useful black-box signal of code coverage.
Partitioning broadens class diversity and makes constrained inputs easier to build. Turns bring these gains earlier.
In third-party readers, \tablao exposes \tn{x/bugs/tablao/bugs} bugs and \tn{x/bugs/tablao/vulns} vulnerabilities. \tn{x/bugs/partition/defects/Word} defects elude both \fandango and \nopart, including \tn{x/bugs/partition/exclusive/word} bugs and \tn{x/bugs/partition/vulns/word} denial-of-service vulnerability that \peach also misses.

Three extensions follow from the inferred classes.

\noindent\emph{Class-seeded fuzzing.} One valid input from each constructible class could seed a coverage-guided fuzzer. Comparing this small, diverse corpus with a larger corpus drawn at natural odds under equal time would test whether class diversity helps it reach deeper code and faults.

\noindent\emph{Boundary probes.} Starting from a valid class, a generator could violate one rule while keeping the others satisfied. Such near-valid inputs would test whether readers reject them consistently and safely, and give any failure a known cause.

\noindent\emph{Weighted turns.} Equal turns spend as many inputs on a class that no longer reaches new parser code as on one that still does. Giving more turns to promising classes, as greybox fuzzers do with seeds~\cite{bohme2016aflfast}, would test what feedback adds.

%% file: sections/availability.tex
The artifact contains \tablao, all specifications and oracles, the bugs and vulnerabilities tracker, run data, and Docker reproduction: \url{https://github.com/fandango-fuzzer/tablao}.

%% file: sections/acknowledgments.tex
The authors used Claude as an assistive software tool for prototyping utility scripts, setting up evaluation automation pipelines, and drafting preliminary text for vulnerability reports. All research design, core system architecture, experimental methodology, analysis, and final text were performed and verified by the authors.

%% file: sections/funding.tex
This work was partially funded by the European Union (ERC~S3, 101093186), by the German Research Foundation (DFG) under grant FR 2955/5-1~(TYPES4STRINGS: Types For Strings), and by the Google PhD Fellowship of José Antonio Zamudio Amaya. Views and opinions expressed are, however, those of the author(s) only and do not necessarily reflect those of the European Union or the European Research Council. Neither the European Union nor the granting authority can be held responsible for them.